\documentclass[%
 reprint, superscriptaddress,
 amsmath,amssymb, aps,prl,
]{revtex4-2}

\usepackage{graphicx,dcolumn,bm,enumerate,eurosym}
\usepackage{amsfonts,amsmath,amsopn,amssymb}
\usepackage{graphicx,graphics}
\usepackage{color,verbatim,mathrsfs,braket,xargs,lipsum}
\usepackage[colorlinks=true, allcolors=blue]{hyperref}
\usepackage{mathtools}
\usepackage[dvipsnames]{xcolor}
\usepackage[colorinlistoftodos,prependcaption,textsize=tiny]{todonotes}
\newcommandx{\unsure}[2][1=]{\todo[linecolor=red,backgroundcolor=red!25,bordercolor=red,#1]{#2}}
\newcommandx{\change}[2][1=]{\todo[linecolor=blue,backgroundcolor=blue!25,bordercolor=blue,#1]{#2}}
\newcommandx{\info}[2][1=]{\todo[linecolor=OliveGreen,backgroundcolor=OliveGreen!25,bordercolor=OliveGreen,#1]{#2}}
\newcommandx{\improvement}[2][1=]{\todo[linecolor=Plum,backgroundcolor=Plum!25,bordercolor=Plum,#1]{#2}}
\newcommandx{\thiswillnotshow}[2][1=]{\todo[disable,#1]{#2}}
\usepackage[normalem]{ulem}

\hypersetup{
    colorlinks,
    linkcolor={blue!50!blue},
    citecolor={blue!50!blue},
    urlcolor={blue!80!black}
}

\usepackage[normalem]{ulem} 
\definecolor{mgreen}{RGB}{1,123,0}

\begin{document}

\preprint{APS/123-QED}

\title{Exact non-Markovian open-quantum-system description of the Mpemba effect on a driven-dissipative bosonic system}

\author{Zahra Jalali-Mola}
\affiliation{School of Physics and CRANN Institute, Trinity College Dublin, Dublin 2, Ireland}

\author{Saeid Asgarnezhad-Zorgabad}
\email{sasgarnezhad93@gmail.com}
\affiliation{Independent Researcher, Dublin, Ireland}
\date{\today}

\begin{abstract}
    The Mpemba effect~(ME), the faster thermalization of a state initially farther from equilibrium, is intrinsically an open-quantum-system problem whose dynamics can be strongly non-Markovian. Here, we formulate an exact, non-perturbative, and non-Markovian description of the ME for a driven bosonic exciton coupled to a thermal Lorentzian bath. We discover that strong system--bath coupling binds the exciton to the bath band edge, and that information backflow from the bath imprints its memory on the exciton. In contrast to the Markovian limit, where all states relax to the same steady state, this backaction moves the fixed point of the dynamics in time, while the bound state causes each initial state to relax toward its own steady state. For initial mixtures of the exciton vacuum and the single-exciton state, we show that the ME is absent both at zero temperature and in the Markovian limit, but emerges transiently through the interplay between bath memory and thermally populated band-edge modes, which we term memory-informed ME~(MIME). Furthermore, for initial states with different coherences, the strength and detuning of a driving pulse switch the MIME on and off, enabling all-optical control over anomalous quantum relaxation beyond perturbative regimes.    

\end{abstract}

\maketitle

\emph{Introduction}---Faster relaxation of a far-from-equilibrium state toward equilibrium compared with initially closer states to equilibrium, known as the Mpemba effect~(ME)~\cite{E_B_Mpemba_1969}, has attracted interest in quantum science~\cite{ares2025quantum} due to its relevance to quantum simulation~\cite{PhysRevLett.133.010402,52y5-8kl2,951q-j8kq} and thermodynamics~\cite{yzjd-pk8h,TEZA20261,wgr5-lb6b}. In general, the ME is controlled by how different initial states overlap with the relaxation channels of the system, which could originate from intrinsic many-body dynamics~(symmetric ME) or from coupling to a thermal environment~(thermal ME). For the symmetric case, where the close-quantum-system formalism is applicable, the ME is often associated with symmetry restoration~\cite{1td3-2vwf,yu2025quantum,LIU20253991}, whereas for the thermal case, the ME is indeed a faster thermalization towards steady state. Despite being an open quantum system in spirit, thermal ME has mostly been analyzed within Markovian frameworks. In that limit, relaxation is monotonic, and thermalization can be characterized by ordering of Liouvillian eigenmodes~\cite{PhysRevLett.133.010403,PhysRevLett.133.140404}. However, relaxation in open-quantum systems with arbitrary system--bath coupling strength is generally non-Markovian~\cite{w3nw-hbjc}, making this Markovian recipe insufficient for a general thermal ME description~\cite{Crotti2026InitialSlip}.

\begin{figure}
    \centering
    \includegraphics[width=1.0\linewidth]{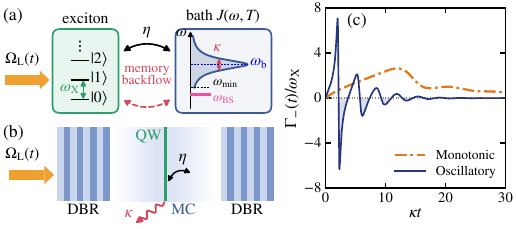}
    \caption{(a) Schematic representation of the work: an exciton with excitation frequency \(\omega_\mathrm{X}\) coupled to a Lorentzian bath with spectral density \(J(\omega)\) possessing arbitrary coupling strength \(\tilde{\eta}:=\eta/\omega_\mathrm{X}\), width \(\kappa\)~(in units of \(\omega_\mathrm{X}\)), and temperature \(T\). (b) A possible microcavity~(MC) implementation of our theory: the exciton resides in the quantum well~(QW), and the MC provides the bath; here, the MC localizes \(\Omega_\mathrm{L}(t)\) to the QW. (c) Decay rate $\Gamma_-(t)$ for weak system--bath coupling, $(\kappa,\tilde{\eta})=(2.0,0.29)$ [orange, dash-dotted; multiplied by 2 for visibility], and strong coupling, $(\kappa,\tilde{\eta})=(1.04,0.89)$ [blue, solid]. Shaded regions, where $\Gamma_-(t)<0$, signal information backflow from the bath, i.e., the breakdown of a Markovian~(Lindblad) description of the relaxation. At long times the strong-coupling rate vanishes, $\Gamma_-(t)\to 0$, revealing bound state formation at the band edge.}
    \label{fig:Fig_Main}
\end{figure}  

Recently, the non-Markovian ME has been discussed by introducing two deterministic timescales associated with the convergence of the time-local generator and the full dynamical map toward the long-time steady state \(\rho(\infty)\). In this framework, \(\rho(\infty)\) is determined by the zero mode of a fixed late-time Liouvillian, whereas the early non-Markovian dynamics are absorbed into a slippage map that changes the amplitudes of the decaying modes~\cite{PhysRevLett.134.220403}. The sole assumption of this work is based on late-time fixed-point formation and the existence of the memory time \(t_\mathrm{m}\);  which is valid for weak system-bath coupling. For the strong-coupling regime, the fixed point is time- or parameter-dependent, and the construction in Ref.~\cite{PhysRevLett.134.220403} becomes insufficient for general non-Markovian open quantum systems and the time scales outlined in Ref.~\cite{PhysRevLett.134.220403} cannot be uniquely identified. Also, the existence of the quantum ME was investigated in terms of a non-Markovian exceptional point, where anomalous relaxation arises from the coalescence of relaxation modes in a non-Hermitian dynamical generator~\cite{zjdz-rqqd}; however, this work did not provide a framework for the non-Markovian ME without exceptional points. These studies have opened the fundamental question of what would be the Mpemba physics when the bath is treated microscopically, the full bath memory kernel is retained throughout the evolution, and strong system--bath hybridization persists for long-time dynamics.
    
\emph{Model}-- To develop a non-Markovianity framework for ME, we consider a simple yet widely used excitonic system interacting with a thermal Lorentzian bath~[see Fig.~\ref{fig:Fig_Main}(a)]. The exciton has transition frequency \(\omega_\mathrm{X}\), and is coupled to a time-dependent coherent field \(\Omega_\mathrm{L}(t)\) with frequency \(\omega_\mathrm{L}\). We describe the exciton dynamics using the annihilation (creation) operators \(b\) (\(b^\dagger\)) satisfying the bosonic commutation relation \([b,b^\dagger]=1\), with 
\(\ket{0}\)
the exciton vacuum and 
\(\ket{1}\equiv b^\dagger\ket{0}\) 
the single-exciton state. This state then interacts with a structured Lorentzian bath at temperature \(T\) and coupling strength \(g_k\), respectively, whose excitation frequencies are \(\omega_k\), and its evolution is described by bosonic annihilation~(creation) operators \(a_k\)~(\(a_k^\dagger\)). In the rotated frame with respect to the \(\omega_\mathrm{L}\), and with \(\Delta_j=\omega_j-\omega_\mathrm{L}\) for \(j\in\{\mathrm{X},k\}\), the total Hamiltonian is \(H=H_\mathrm{S}+H_\mathrm{B}+H_\mathrm{I}\), where \(H_\mathrm{S}=\Delta_\mathrm{L}b^\dagger b+\Omega_\mathrm{L}(t)(b+b^\dagger)\), with \(\Delta_\mathrm{L}\equiv\Delta_\mathrm{X}\), and \(H_\mathrm{B}=\sum_k\Delta_k a_k^\dagger a_k\) are system and bath Hamiltonians, respectively, and \(H_\mathrm{I}=\sum_k g_k(b^\dagger a_k+\mathrm{H.c.})\) represents the interaction Hamiltonian. 

We consider the initial state of the system bath as \(\rho_\mathrm{T}(0)=\rho_\mathrm{S}(0)\otimes\rho_\mathrm{B}\), where \(\rho_\mathrm{B}=Z_\mathrm{B}^{-1}\exp(-\beta H_{\mathrm{B}}^{(0)})\) is the thermal bath state, with \(H^{(0)}_\mathrm{B}=\sum_k\hbar\omega_k a_k^\dagger a_k\) the bath Hamiltonian in the laboratory frame, \(\beta=1/(k_\mathrm{B}T)\) is the inverse temperature, and \(Z_\mathrm{B}=\mathrm{Tr}_\mathrm{B}[\exp(-\beta H^{(0)}_\mathrm{B})]\) is the bath partition function. We solve the Liouville equation for \(\rho_\mathrm{T}(t)\) as \(\rho_\mathrm{T}(t)=U(t)\rho_\mathrm{T}(0)U^\dagger(t)\), with \(U(t)=\mathcal{T}\exp\{-(\mathrm{i}/\hbar)\int_0^t d\tau\,H(\tau)\}\) and \(\mathcal{T}\) the time-ordering operator~\cite{breuer2002theory}. To obtain the reduced system evolution, \(\rho_\mathrm{S}(t)=\mathrm{Tr}_\mathrm{B}[\rho_\mathrm{T}(t)]\), we use the bosonic coherent-state representation~\cite{klauder1985coherent} for the exciton and bath and rewrite the total system--bath dynamics in terms of the path-integral form~\cite{PhysRevA.62.033821,PhysRevB.78.235311}. We then explicitly trace over all environmental modes using the Feynman--Vernon influence-functional formalism~\cite{FEYNMAN1963118,RevModPhys.62.867}, which expresses the reduced dynamics in terms of the stationary coherent-state paths of the total action~\cite{exner2012open,PhysRevLett.121.040602,PhysRevResearch.6.013135}. For \(T\neq0\) the exact non-Markovian master equation for this problem was obtained previously~\cite{PhysRevResearch.4.023141,PhysRevLett.133.050401,zhang2019exact}. Here, we derive our master equation for the driven dissipative case~\cite{SM}.

\emph{Master equation}-- By performing the trace over the bath degrees of freedom and applying boundary conditions, we find and represent \(\rho_\mathrm{S}(t)\) in terms of three auxiliary functions: the homogeneous propagator \(u(t)\)~[whose time-backward correspondence satisfies \(\tilde{u}(\tau,t)=u^*(t-\tau)\)], the nonequilibrium Green's function \(v(\tau,t)\), and the drive-induced function \(h(t)\) that are given by
\begin{align}
    \left(\partial_\tau +\mathrm{i}\Delta_\mathrm{L}\right) u(\tau)
    &=-\int_0^\tau d\tau'\, f(\tau-\tau')u(\tau'),
\label{eq:u_dyson_main}
\end{align}
\begin{align}
    \left(\partial_\tau + \mathrm{i}\Delta_\mathrm{L} \right)v(\tau,t)
    &=-\int_0^\tau d\tau'\, f(\tau-\tau')v(\tau',t)\nonumber\\&+\int_0^{t} d\tau'\, \tilde f(\tau-\tau')\tilde u(\tau',t),
    \label{eq:v_dyson_main}
\end{align}
\begin{align}
    \left(\partial_\tau+\mathrm{i}\Delta_\mathrm{L}\right) h(\tau)
    &=-\int_0^\tau d\tau'\, f(\tau-\tau')h(\tau')-\mathrm{i}\Omega_\mathrm{L}(\tau),
    \label{eq:h_dyson_main}
\end{align}
where \(f(\tau-\tau')=\sum_k|g_k|^2\exp\{-\mathrm{i}\Delta_k(\tau-\tau')\}\) and \(\tilde{f}(\tau-\tau')=\sum_k|g_k|^2n_k(\mathrm{T})\exp\{-\mathrm{i}\Delta_k(\tau-\tau')\}\) represent the dissipation and noise memory kernels, respectively, and \(n_k(T)=\mathrm{Tr}_\mathrm{B}[a_k^\dagger a_k\rho_\mathrm{B}]\) is the occupation number. We write these kernels in terms of the spectral density \(J(\omega)=\sum_k|g_k|^2\delta(\omega-\omega_k)\), through mapping, \(n_k\mapsto n(\omega)\) and \(\sum_k|g_k|^2\mapsto\int_0^\infty d\omega\,J(\omega)\).        

Our finite-temperature auxiliary functions differ from the previous master equation~\cite{zhang2019exact}, mainly because of the existence of \(v(\tau,t)\) and \(h(t)\), which relate memory kernels to forward and backward propagation and the pump field. To delve into this difference, we derive the master equation by considering \(R(t)=\partial_tu(t)/u(t)\) and define the renormalized Lamb shift as \(s(t)=\mathrm{i}[R(t)-R^*(t)]/2\), the zero-temperature and finite-temperature renormalized decay rates as
\begin{align}
    \gamma(t)&=-\frac{1}{2}[R(t)+R^*(t)],\\
    \tilde{\gamma}(t)&=\partial_tv(t,t)-[R(t)+R^*(t)]v(t,t),
\end{align}
respectively, and the renormalized driving field is \(r(t)=\mathrm{i}[\partial_th(t)-h(t)R(t)]\). The effective Hamiltonian of the system can be written as \(H_\mathrm{eff}(t)=\hbar[s(t)b^\dagger b+r(t)b^\dagger+r^*(t)b]\), and the emission and absorption rates are \(\Gamma_-(t)=2\gamma(t)+\tilde{\gamma}(t)\) and \(\Gamma_+(t)=\tilde{\gamma}(t)\), respectively. We then write the dissipator as \(\mathcal D[b_\nu]\rho_\mathrm{S}(t)=b_\nu\rho_\mathrm{S}(t)b_\nu^\dagger-(1/2)\{b_\nu^\dagger b_\nu,\rho_\mathrm{S}(t)\}\) for \(\nu\in\{+,-\}\), with \(b_-\equiv b\) and \(b_+\equiv b^\dagger\). Finally, we obtain the exact non-Markovian master equation of the finite-temperature driven-dissipative exciton as~\cite{SM}
\begin{align}
    \partial_t\rho_\mathrm{S}(t)&=-\frac{\mathrm{i}}{\hbar}[H_\mathrm{eff}(t),\rho_\mathrm{S}(t)]+\sum_{\nu}\Gamma_\nu(t)\mathcal D[b_\nu]\rho_\mathrm{S}(t),
\label{Eq:Mater_Equation_Exact}
\end{align}
including finite-temperature corrections in absorption and emission decay channels~\cite{zhang2019exact,PhysRevResearch.4.023141,PhysRevLett.133.050401}, here extended to a time-dependent coherent drive through \(h(t)\) and \(r(t)\).

\emph{Conceptual framework}-- In what follows, we show that the previous Markovian~\cite{doi:10.1073/pnas.1701264114,rbt4-psfd} and non-Markovian~\cite{PhysRevLett.134.220403} principles, such as late-time steady state and Liouvillian eigenvalue decomposition, are indeed limiting cases of our full-time non-Markovian evolution described by Eq.~\eqref{Eq:Mater_Equation_Exact}. In particular, in the absence of driving and when no bound state forms, so that \(u(t\to\infty)=0\), we can achieve the Gibbs state by rewriting the late-time steady-state solution of Eq.~\eqref{Eq:Mater_Equation_Exact} as \(\rho_\mathrm{S}(\infty)=Z_{\infty}^{-1}\mathrm{e}^{-\beta H_{\infty}}\), for \(Z_{\infty}=\mathrm{Tr}_\mathrm{S}[\exp(-\beta H_\infty)]\) and \(H_\infty=-\beta^{-1}\ln(Z_\mathrm{B}^{-1}\mathrm{Tr}_\mathrm{B}e^{-\beta H^{(0)}})\)~\cite{RevModPhys.92.041002}. In the weak-coupling regime where \(g_k\to0\), we obtain \(H_\mathrm{I}\to0\); then inserting \(H=H_\mathrm{B}+H_\mathrm{S}\) into the equation for \(H_\infty\) yields \(H_\infty=H_\mathrm{S}\) and we retrieve the Gibbs state as \(\pi_\beta=Z_\mathrm{S}^{-1}\mathrm{e}^{-\beta H_\mathrm{S}}\)~\cite{TEZA20261}. However, for \(H_\mathrm{I}\neq 0\), system-bath hybridization is strong, \(H_\infty\neq H_\mathrm{S}\) and we expect \(\rho_\mathrm{S}(t_\infty)\neq\pi_\beta\). 

To compare Eq.~\eqref{Eq:Mater_Equation_Exact} with the finite-memory-time non-Markovian ME~\cite{PhysRevLett.134.220403} we rewrite Eq.~\eqref{Eq:Mater_Equation_Exact} as \(\partial_t\rho_\mathrm{S}(t)=\mathcal{L}(t;J,\Omega_\mathrm{L})\rho_\mathrm{S}(t)\), which admits a solution of the form \(\rho_\mathrm{S}(t)=\Lambda(t)\rho_\mathrm{S}(0)\), with \(\Lambda(t):=\mathcal{T}\exp\{\int_0^t\mathcal{L}(t')dt'\}\)
~\footnote{Note that \(\mathcal{L}(t)\) is singular at the times where \(u(t)=0\), since all its rates depend on \(R(t)=\partial_tu(t)/u(t)\), whereas the dynamical map \(\Lambda(t)\) remains finite and is fully determined by \(u\), \(v\) and \(h\)~\cite{SM}.}.
We then define memory-time as \(t_\mathrm{m}\) after which time-local generator \(\mathcal{L}_\mathrm{m}:=\mathcal{L}(t\geq t_\mathrm{m})\) is fixed and its associated quantities such as \(s(t)\) and \(\Gamma_\pm(t)\) become time-independent; namely, \(s(t)\to s(t_\mathrm{m})\), \(\Gamma_\pm(t)\to\Gamma_\pm(t_\mathrm{m})\). 
Using this approximation, we obtain \(||\mathcal{L}(t)\rho_\mathrm{S}(\infty)||<\epsilon\) and \(\Lambda(t)\approx\exp\{(t-t_\mathrm{m})\mathcal{L}_\mathrm{m}\}\mathcal{S}\), while the dynamics within \(t\in[0,t_\mathrm{m}]\) are absorbed into the slippage map \(\rho_\mathrm{S}(t_\mathrm{m})=\mathcal{S}\rho_\mathrm{S}(0)\). We obtain the stationary state using the late-time Liouvillian \(\mathcal{L}_\mathrm{m}\), while its decaying eigenmodes contribute time-dependent corrections to \(\rho_\mathrm{S}(\infty)\).
These eigenmodes are time-independent, and their amplitudes are determined by \(\mathcal{S}\rho_\mathrm{S}(0)\), which matches the framework developed in~\cite{PhysRevLett.134.220403}. 
This late-time decomposition requires the convergence of \(\mathcal{L}(t)\) to \(\mathcal{L}_\mathrm{m}\), rather than monotonic relaxation toward \(\rho_\mathrm{S}(\infty)\). 
For system-bath coupling parameters whose exciton dynamics exhibit long-lived oscillations accompanied by time-dependent relaxation coefficients, the fixed-generator approximation is insufficient to describe the observed oscillatory regime. 
In particular, when a bound state forms, \(u(t)\to Z\,e^{-\mathrm{i}E_\mathrm{BS}t}\) with \(0<Z<1\), so that \(R(t)\to-\mathrm{i}E_\mathrm{BS}\) and \(\gamma(t),\tilde{\gamma}(t)\to0\): the late-time generator becomes purely unitary and possesses no unique fixed point. Consequently, the decomposition of Ref.~\cite{PhysRevLett.134.220403} does not apply, and the full time-dependent generator in Eq.~\eqref{Eq:Mater_Equation_Exact} is retained to analyze ME. 

\emph{Undriven case}-- To numerically test the discussion outlined above for an exciton interacting with a thermal bath, we first assume \(\Omega_\mathrm{L}(t)=0\) and consider a Lorentzian spectral density
\begin{equation}
    J(\omega)=\frac{\eta}{2\pi}\frac{\kappa}{(\omega-\omega_b)^2+\kappa^2/4}\,\Theta(\omega-\omega_\mathrm{min}),
    \label{Eq:Lorentzian_Bath}
\end{equation}
where \(\eta\) controls the system--bath energy exchange, and \(2\kappa^{-1}\) sets the reservoir memory time, and the Heaviside function \(\Theta(\omega-\omega_\mathrm{min})\) models the low-frequency cutoff of the cavity continuum, creating a band edge at \(\omega=\omega_\mathrm{min}\)~(we use \(\omega_\mathrm{min}=0.15\,\omega_\mathrm{X}\)). We take $\int d\omega\,J(\omega)/\omega<\omega_\mathrm{X}$, which ensures that $H$ has a stable ground state. Experimentally, this spectral density can be achieved in a dispersive microcavity, where the exciton resides in a quantum well placed inside its defect layer~(see Fig.~\ref{fig:Fig_Main}(b)). By engineering the microcavity layers' thickness, \(\Omega_\mathrm{L}(t)\) can be coupled strictly to the quantum well transitions~\cite{PhysRevB.79.201303}. We then assume a diagonal initial state \(\rho_\mathrm{S,\mathrm{11}}(0)\in\{0.2,0.5\}\) and \(\rho_\mathrm{S,10}(0)=0\) for the exciton, and consider fixed experimentally feasible parameters such as \(T=200~\mathrm{K}\), \(\hbar\omega_\mathrm{X}=\hbar\omega_\mathrm{b}=0.15~\mathrm{eV}\), but assume \(\eta\) and \(\kappa\) as control parameters. 

By numerically solving Eqs.~\eqref{eq:u_dyson_main}--\eqref{eq:h_dyson_main}, we achieve \(\rho_\mathrm{S}(\infty)\) as a diagonal density matrix with components \(\rho_\mathrm{S,\mathrm{00}}=0.93,\rho_\mathrm{S,\mathrm{11}}=0.07\) for \(\rho_\mathrm{S,11}(0)=0.5\) and \((\kappa,\tilde{\eta})=(1.04,0.89)\), which is related to the band edge at \(\omega=\omega_\mathrm{min}\) in Eq.~\eqref{Eq:Lorentzian_Bath} supporting a bound state. We obtain \(|u(t\to\infty)|^2=Z^2\neq0\) and \(\langle b^\dagger b\rangle(\infty)=Z^2\rho_\mathrm{S,11}(0)+v(\infty,\infty)\), with \(Z^2\approx0.08\). Hence \(\rho_\mathrm{S}(\infty)\) retains a memory of the initial condition that cannot be written as a Gibbs state with a unique effective Hamiltonian, namely, \(\rho_\mathrm{S}(\infty)\neq\pi_\beta\). We note that although \(k_\mathrm{B}T\ll\hbar\omega_\mathrm{X}\), bath modes near the band edge are thermally populated and contribute a finite \(v(t,t)\).

To test the applicability of the Liouvillian-eigenvalue decomposition based on the slippage map~\cite{PhysRevLett.134.220403}, we rewrite Eq.~\eqref{Eq:Mater_Equation_Exact} as \(\partial_t\rho_\mathrm{S}(t)=\mathcal{L}(t)\rho_\mathrm{S}(t)\) and explicitly compute its eigenvalues and eigen-operators. 
In particular, we obtain the exact instantaneous eigenvalues
\begin{equation}
    \lambda_{mn}(t)=-(m+n)\,\gamma(t)-\mathrm{i}(m-n)\,s(t),
    \label{Eq:lambda_main}
\end{equation}
where \(m,n\in\{0,1,2,\dots\}\) label the relaxation modes associated with the normally
ordered moments \(\langle b^{\dagger n}b^{m}\rangle\): modes with \(m=n\) describe
populations, while those with \(m\neq n\) describe coherences, which additionally rotate
at frequency \((m-n)s(t)\). These eigenvalues are independent of
\(\tilde\gamma(t)\) and of the drive. 
For \(\gamma(t)>0\), the right eigen-operator corresponding to 
\(\lambda_{00}(t)=0\)
is a displaced thermal state with occupation \(\Gamma_+(t)/[\Gamma_-(t)-\Gamma_+(t)]\) and amplitude \(\mathrm{i}r(t)/R(t)\)~\cite{SM}. Dissimilar to Ref.~\cite{PhysRevLett.134.220403}, where the converged late-time generator inherits the eigenvalue ordering \(\mathrm{Re}(\lambda_\mu)\leq0\) from the CPTP property of the dynamical map~\footnote{Ref.~\cite{PhysRevLett.134.220403} states: ``\textit{Because of the complete positivity of $\hat{\Lambda}(\tau)$, $\mathrm{Re}(\lambda_\mu)\leq 0$ with $\lambda_1=0$, $\mathrm{Tr}(\hat F_\mu)=0$ for $\lambda_\mu\neq 0$.}'' These properties hold for the converged generator \(\hat{\mathcal{L}}_m\): trace preservation implies \(\lambda_1=0\) and \(\mathrm{Tr}(\hat F_\mu)=0\) for \(\lambda_\mu\neq0\), whereas \(\mathrm{Re}(\lambda_\mu)\leq0\) follows from the contractivity of the CPTP semigroup \(e^{\tau\hat{\mathcal{L}}_m}\). They do not constrain the instantaneous generator \(\hat{\mathcal{L}}(\tau)\) at finite times, whose eigenvalues acquire positive real parts whenever the dynamics is not CP-divisible.}, in our case, the eigenvalues are \textit{dynamical} objects whose real parts change sign whenever \(\gamma(t)<0\) [Eq.~\eqref{Eq:lambda_main}]. Moreover, when a bound state forms, \(\gamma(t),\tilde\gamma(t)\to0\) and \(\mathcal{L}(t)\) converges to a purely unitary generator: the unique steady state and the finite memory time assumed in Ref.~\cite{PhysRevLett.134.220403} do not exist, and the bath memory must be retained explicitly throughout the evolution. Our dynamics therefore do not follow the recipe presented in Ref.~\cite{PhysRevLett.134.220403}.

In the view of late-time dynamics, for a system exhibiting a pure decay~(\(\Gamma_-(t)>0\); see orange curve in Fig.~\ref{fig:Fig_Main}(c)), \(\rho_\mathrm{S}(t)\) approaches the instantaneous fixed point of \(\mathcal{L}(t)\), namely a displaced thermal state with occupation \(\Gamma_+(t)/[\Gamma_-(t)-\Gamma_+(t)]\) and amplitude \(\mathrm{i}r(t)/R(t)\)~\cite{SM}, either monotonically or after logarithmic spirals around it~\cite{8rw5-m26h,10.1063/5.0217702}, depending on the ratio \(s(t)/\gamma(t)\). However, information backflow from the bath~(\(\Gamma_-(t)<0\), implying \(\gamma(t)<0\); see Fig.~\ref{fig:Fig_Main}(c)) induces a backaction that moves the fixed point in time and, during these intervals, renders it unstable, since all modes of Eq.~\eqref{Eq:lambda_main} with \(m+n>0\) then grow simultaneously. Hence, the relaxation of different initial states must be measured with respect to a moving fixed point, which can be captured neither in Markovian frameworks~\cite{doi:10.1073/pnas.1701264114,rbt4-psfd}, where the fixed point is time-independent, nor in the finite-memory-time decomposition of Ref.~\cite{PhysRevLett.134.220403}; whether this leads to ME is determined below~[Eq.~\eqref{Eq:D_main}].

\begin{figure}
    \centering
    \includegraphics[width=1\linewidth]{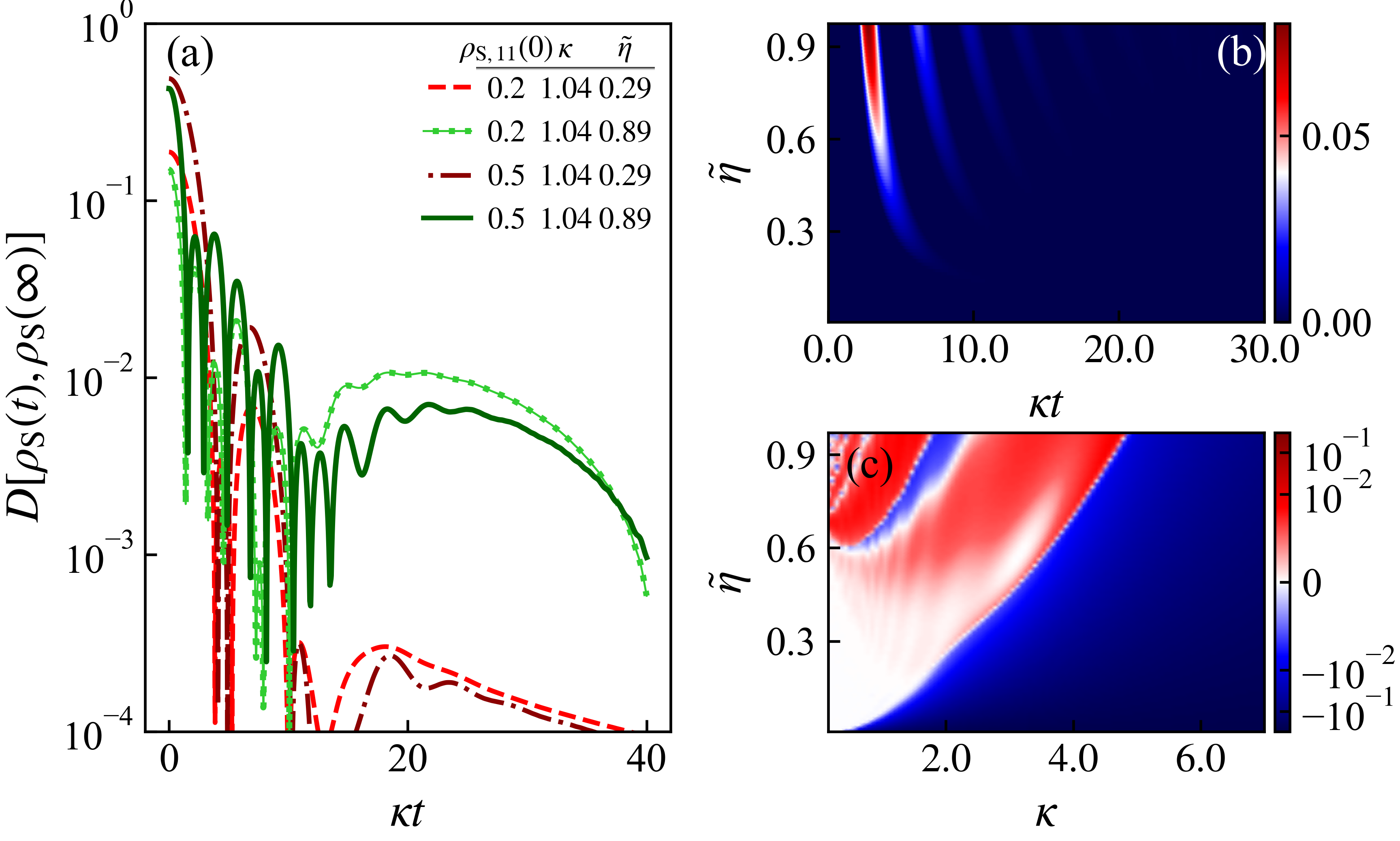}
    \caption{(a) \(D[\rho^{(\jmath)}_\mathrm{S}(t),\rho^{(\jmath)}_\mathrm{S}(\infty)]\), calculated by numerically solving Eqs.~\eqref{eq:u_dyson_main}--\eqref{eq:h_dyson_main} with the exact dynamical map for \(\Omega_\mathrm{L}(t)=0\), \(\Delta_\mathrm{L}=0\), and \(\rho_\mathrm{S,11}(0)\in\{0.2,0.5\}\). We use red and dark-red colors to identify the dynamics for \((\kappa,\tilde{\eta})=(1.04,0.29)\), while we employ green and dark-green colors to represent dynamics for \((\kappa,\tilde{\eta})=(1.04,0.89)\). (b) Trace-distance growth rate \(\mathcal{D}(\tilde{\eta},t)=\max[0,\partial_tD[\rho^{(0.5)}_\mathrm{S}(t),\rho^{(0.2)}_\mathrm{S}(t)]]\) for \(\kappa=1.04\). (c) Mpemba gap \(\Delta_\mathrm{M}\) at \(\kappa t=20\) versus \((\kappa,\tilde{\eta})\), evaluated with respect to each state's own asymptote~(symmetric logarithmic color scale).}
    \label{Fig_Population_ME}
\end{figure}

Following these qualitative insights, we now investigate the ME by fixing \(\omega_\mathrm{X}=\omega_\mathrm{b}\), \(\Omega_\mathrm{L}(t)=0\), assuming initial conditions as \(\rho_\mathrm{S,11}(0)\in\{0.2,0.5\}\), and considering \((\kappa,\tilde\eta)\) as control parameters. We then solve Eqs.~\eqref{eq:u_dyson_main}--\eqref{eq:h_dyson_main} numerically and construct \(\rho_\mathrm{S}(t)\) from the exact dynamical map determined by \(u\), \(v\) and \(h\)~\cite{SM}, which remains regular at the zeros of \(u(t)\) where the rates of Eq.~\eqref{Eq:Mater_Equation_Exact} diverge. Since the asymptotic state depends on the initial condition, we calculate the trace distance of each state to its own asymptote, \(D[\rho_{\rm S}^{(\jmath)}(t),\rho_{\rm S}^{(\jmath)}(\infty)] ={\rm Tr}[|\rho_{\rm S}^{(\jmath)}(t)-\rho_{\rm S}^{(\jmath)}(\infty)|]/2\), with $\jmath\in\{0.2,0.5\}$ denoting the initial condition. We analyze \(D[\cdot]\) for the two sets of bath parameters: (i) \((\kappa,\tilde\eta)=(1.04,0.29)\), corresponding to weak system-bath coupling~(red and dark-red curves in Fig.~\ref{Fig_Population_ME}(a)), and (ii) stronger system-bath coupling \((\kappa,\tilde\eta)=(1.04,0.89)\), shown by green and dark-green curves in Fig.~\ref{Fig_Population_ME}(a). In both cases, \(u(t)\) oscillates and \(\gamma(t)\) becomes negative in time intervals; however, the band edge of Eq.~(7) supports a bound state with weight \(Z^2\sim10^{-9}\) for set (i), but \(Z^2\approx0.08\) for set (ii), so that only for set (ii) \(|u(t)|^2\) converges to a nonzero value. Then, light red and light green colors represent the weak and strong coupling dynamics for \(\rho_\mathrm{S,11}(0)=0.2\), while we use dark-red and dark-green color codes to show weak and strong couplings for \(\rho_\mathrm{S,11}(0)=0.5\), respectively.

For \((\kappa,\tilde\eta)=(1.04,0.29)\), namely, weak system-bath coupling, we achieve \(D[\rho^{(\jmath)}_\mathrm{S}(t),\rho^{(\jmath)}_\mathrm{S}(\infty)]\approx0\) for all initial conditions, and the two curves nearly coincide at late times; hence, no appreciable ME occurs, as shown by the red and dark-red curves in Fig.~\ref{Fig_Population_ME}(a). 
However, analyzing the trace distance for \((\kappa,\tilde{\eta})=(1.04,0.89)\), we reveal the ME condition \(D[\rho^{(0.5)}_\mathrm{S}(t),\rho^{(0.5)}_\mathrm{S}(\infty)]>D[\rho^{(0.2)}_\mathrm{S}(t),\rho^{(0.2)}_\mathrm{S}(\infty)]\) at earlier times~[hereafter we have used shorthand notation \(\rho_\mathrm{S,\jmath}(t):=\rho_\mathrm{S,11}^{(\jmath)}(t)\); where \(\jmath\in\{0.2,0.5\}\) denotes initial condition], followed by a transient reversed ordering for \(\kappa t\in[10,38]\), namely, \(D[\rho^{(0.5)}_\mathrm{S}(t),\rho^{(0.5)}_\mathrm{S}(\infty)]<D[\rho^{(0.2)}_\mathrm{S}(t),\rho^{(0.2)}_\mathrm{S}(\infty)]\), as shown by the dark-green and green curves in Fig.~\ref{Fig_Population_ME}(a). Since \(\rho_\mathrm{S,10}=0\), ME emerges only because of the population changes. Here, decay channels \(\Gamma_\pm(t)\) do not change the oscillations of trace distances at the transient times; however, strong system-bath coupling alters the exciton trajectories for the two initial states, which mediates memory-informed ME~(MIME).

We elucidate the physical origin of the MIME as follows: for diagonal initial states, the exact populations depend on \(\rho_{\mathrm{S},\jmath}(0)\) only through the term \(\rho_{\mathrm{S},\jmath}(0)|u(t)|^2\partial_v[v^n/(1+v)^{n+1}]\)~\cite{SM}. For \(T=0\), \(\tilde{f}(\cdot)=0\) and from Eq.~\eqref{eq:v_dyson_main}, \(v(t,t)=0\), and we achieve
\begin{equation}
    D[\rho^{(\jmath)}_\mathrm{S}(t),\rho^{(\jmath)}_\mathrm{S}(\infty)]=\rho_{\mathrm{S},\jmath}(0)\,\big||u(t)|^2-Z^2\big|.
\label{Eq:D_main}
\end{equation}
In the Markovian limit, only bath modes near \(\omega_\mathrm{X}\) contribute, where \(n(\omega_\mathrm{X})\approx2\times10^{-4}\); hence \(v(t,t)\approx0\) and \(D\propto\rho_{\mathrm{S},\jmath}(0)\). In both limits, the ratio of the two trace distances is time independent; hence, no ME occurs. More generally, we define \(\mathcal{A}(t)=|u(t)|^2-Z^2\) and \(\mathcal{B}(t)=v(t,t)-v(\infty,\infty)\), which quantify the memory and thermal contributions, respectively. For $v\ll1$ and $|u(t)|^2\ll1$, \(D[\rho_{\rm S}^{(\jmath)}(t),\rho_{\rm S}^{(\jmath)}(\infty)]\simeq |\rho_{{\rm S},\jmath}(0)\mathcal{A}(t)+\mathcal{B}(t)|\), and the initially farther state becomes the closer one if and only if~\cite{SM}
\begin{equation}
-\frac{\mathcal{B}(t)}{\mathcal{A}(t)}>
\frac{\rho_{{\rm S},0.2}(0)+\rho_{{\rm S},0.5}(0)}{2}.
\label{Eq_ME_condition}
\end{equation}
The ME thus requires the thermal contribution to oppose the memory contribution and to exceed it by the mean initial population. The criterion is exact for the distance measured by \(\langle b^\dagger b\rangle\) and, for the trace distance, reproduces the exact ordering at the majority of the times we test for $\kappa t\in[10,40]$ across the parameter range of Fig.~\ref{Fig_Population_ME}(c) with $\kappa\le3$. For set (ii), it predicts the reversed ordering for $10\lesssim\kappa t\lesssim38$, in agreement with Fig.~\ref{Fig_Population_ME}(a), yielding the observation of MIME. For set (i), the condition is also met at late times, but both distances are negligible.    

To uncover the role of bath memory on the MIME, we evaluate the trace-distance growth rate \(\mathcal{D}=\max[0,\partial_tD[\rho^{(0.5)}_\mathrm{S}(t),\rho^{(0.2)}_\mathrm{S}(t)]]\) as a function of \(\tilde{\eta}\). In the weak coupling regime, \(\mathcal{D}\approx0\) and there is no backaction to the exciton, indicating that the two relaxation trajectories lose distinguishability monotonically as they approach their asymptotic states~(see blue region in Fig.~\ref{Fig_Population_ME}(b)). In contrast, stronger system–bath coupling leads to pronounced memory-induced information backflow, manifested by positive values of \(\mathcal{D}\)~(see red region in Fig.~\ref{Fig_Population_ME}(b)). Here, the two evolving states become temporarily more distinguishable and move farther apart, signaling information backflow. To gain a deeper insight into this late-time behavior, we then compute the Mpemba gap \(\Delta_\mathrm{M}=D[\rho^{(0.2)}_\mathrm{S}(t),\rho^{(0.2)}_\mathrm{S}(\infty)]-D[\rho^{(0.5)}_\mathrm{S}(t),\rho^{(0.5)}_\mathrm{S}(\infty)]\) for \(\kappa t=20\) as a function of \((\kappa,\tilde{\eta})\). For \(\tilde{\eta}\to0\), we reveal the closed-system limit; there is no energy flow to the bath, and the trace distance remains constant within \(\kappa t\in[0,20]\)~(blue region in Fig.~\ref{Fig_Population_ME}(c)). For $\tilde{\eta}\ll\kappa$, we approach the Markovian limit, where the trace
distances keep their initial ordering (blue region in Fig.~\ref{Fig_Population_ME}(c)). For larger $\tilde{\eta}$, we observe regions with a small positive Mpemba gap at $\kappa t=20$~(red regions in Fig.~\ref{Fig_Population_ME}(c)), implying MIME.       

\emph{Driven case}-- Building upon these insights, we now explore the driven case by assuming the previous parameters, but for initial states with different coherences, \(\rho_{{\rm S},10}(0)=0.4\) and \(0.5\) for \(\rho_{{\rm S},11}(0)=0.2\) and \(0.5\), respectively, and a pulse \(\Omega_{\rm L}(t)=\Omega_{\rm L}^0\exp\{-(t-t_0)^2/(2\sigma_t^2)\}\) with \(\kappa t_0=15\) and \(\kappa\sigma_t\approx4.2\)~(full width at half maximum of about \(41~\mathrm{fs}\)). Because the bound state preserves a rotating coherence, \(\rho_{\rm S}^{(\jmath)}(\infty)\) now denotes the asymptotic trajectory obtained from the bound-state parts of \(u\) and \(h\) and from \(v(\infty,\infty)\).

\begin{figure}
    \centering
    \includegraphics[width=1.0\linewidth]{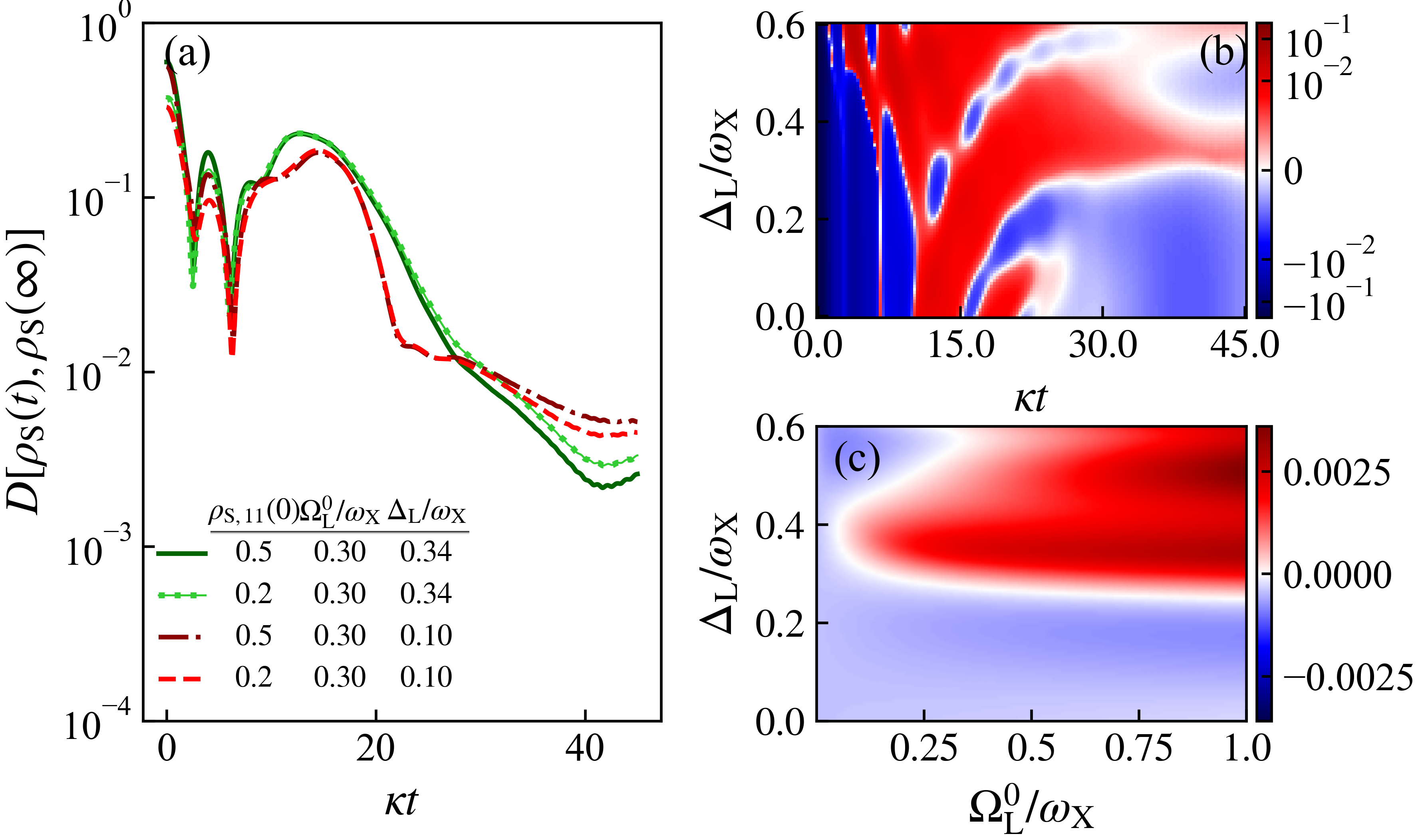}
    \caption{(a) Trace distance of the driven exciton to the asymptotic trajectory of each state for \(\rho_\mathrm{S,11}(0)\in\{0.2,0.5\}\) with \(\rho_\mathrm{S,10}(0)=0.4\) and \(0.5\), respectively, \((\kappa,\tilde{\eta})=(1.04,0.89)\), and \(\Omega_\mathrm{L}^0=0.3\,\omega_\mathrm{X}\). For \(\Delta_\mathrm{L}=0.34\,\omega_\mathrm{X}\) (green and dark-green curves), multiple crossings lead to MIME, whereas for \(\Delta_\mathrm{L}=0.10\,\omega_\mathrm{X}\) (red and dark-red curves), the initial ordering is restored. (b) Mpemba gap \(\Delta_\mathrm{M}\) versus time and detuning for \(\Omega_\mathrm{L}^0=0.3\,\omega_\mathrm{X}\)~(symmetric logarithmic color scale). (c) \(\Delta_\mathrm{M}\) at \(\kappa t=30\) versus field strength and detuning. Red (blue) regions denote MIME (initial ordering). Other parameters are the same as in Fig.~\ref{Fig_Population_ME}.}
    \label{Fig_ME_Coherence_Assist}
\end{figure}

The pulse displaces both states by the same $h(t)$. For equal initial coherences, we find that it changes the magnitude of $\Delta_{\rm M}$ but not its sign. For different coherences, the pulse interferes differently with each state and can reverse their ordering. For $\Omega_{\rm L}^0=0.3\omega_{\rm X}$ and $\Delta_{\rm L}=0.34\omega_{\rm X}$, the trace distances cross several times and settle into a reversed ordering after the pulse, i.e., MIME~[green and dark-green curves in Fig.~\ref{Fig_ME_Coherence_Assist}(a)]. For $\Delta_{\rm L}=0.10\omega_{\rm X}$, the initial ordering is restored for $\kappa t\gtrsim26$~[red and dark-red curves in Fig.~\ref{Fig_ME_Coherence_Assist}(a)]. Figure~\ref{Fig_ME_Coherence_Assist}(b) shows $\Delta_{\rm M}(t)$ versus $\Delta_{\rm L}$ for $\Omega_{\rm L}^0=0.3\omega_{\rm X}$. At $\kappa t=30$, MIME occurs for $0.27\lesssim\Delta_{\rm L}/\omega_{\rm X}\lesssim0.54$ at this field strength~[red region in Fig.~\ref{Fig_ME_Coherence_Assist}(c)], whereas the initial ordering is preserved for smaller detunings; hence \(\Omega_\mathrm{L}(t)\) switches the MIME on and off. The switching requires near-maximal initial coherences.

\emph{Conclusion}-- We formulated an exact, non-perturbative, and non-Markovian master equation for a driven bosonic exciton coupled to a thermal Lorentzian bath, and used it to describe the ME beyond the late-time Liouvillian picture. Bath memory renders the decay rates and Lamb shift time-dependent, so that the eigenvalues of the time-local generator change sign under information backflow and its fixed point moves in time. When the band edge of the bath supports a bound state, the generator becomes unitary at late times and each initial state relaxes toward its own steady state; hence, neither a unique steady state nor a finite memory time exists, and the decomposition of Ref.~\cite{PhysRevLett.134.220403} does not apply. For initial mixtures of \(\ket{0}\) and \(\ket{1}\), we showed that the ME is absent both at \(T=0\) and in the Markovian limit, where the ratio of the trace distances is time-independent, and emerges only when bath memory and thermally populated band-edge modes act together [Eq.~\eqref{Eq:D_main}], yielding MIME. For initial states with different coherence, a driving pulse switches the MIME
on and off through its strength and detuning. Our results show that bath memory must be retained explicitly to describe Mpemba physics in strongly coupled open quantum systems.

\newpage
\clearpage
\onecolumngrid

\setcounter{secnumdepth}{3}

\setcounter{section}{0}
\setcounter{subsection}{0}
\setcounter{subsubsection}{0}
\setcounter{equation}{0}
\setcounter{figure}{0}
\setcounter{table}{0}
\setcounter{page}{1}

\renewcommand{\thesection}{S\arabic{section}}
\renewcommand{\thesubsection}{\thesection.\arabic{subsection}}
\renewcommand{\thesubsubsection}{\thesubsection.\arabic{subsubsection}}

\makeatletter
\renewcommand{\p@subsection}{}
\renewcommand{\p@subsubsection}{}
\makeatother

\renewcommand{\theequation}{S\arabic{equation}}
\renewcommand{\thefigure}{S\arabic{figure}}
\renewcommand{\thetable}{S\arabic{table}}
\renewcommand{\thepage}{S\arabic{page}}

\begin{center}

{\large\bfseries
Exact non-Markovian open-quantum-system description
of the Mpemba effect on a driven-dissipative
bosonic system\par}

\vspace{0.6em}

{\bfseries SUPPLEMENTARY INFORMATION\par}

\vspace{1em}

Zahra Jalali-Mola$^{1}$ and
Saeid Asgarnezhad-Zorgabad$^{2}$

\vspace{0.5em}

{\small
$^{1}$School of Physics and CRANN Institute,
Trinity College Dublin, Dublin 2, Ireland

$^{2}$Independent Researcher, Dublin, Ireland
}

\end{center}

\vspace{1em}

\begin{quote}
\small
In this Supplementary Information (SI), we present the detailed quantitative steps leading to the exact non-Markovian description of the Mpemba effect discussed in the main text. We begin by providing a step-by-step derivation of the exact non-Markovian master equation, Eq.~(6) of the main text, based on the Feynman--Vernon influence-functional formalism in the bosonic coherent-state representation~( \S\,\ref{Sec:Derivation_Master_Equation}). We then derive the spectral decomposition of the corresponding time-dependent generator, namely, its eigenvalues and right and left eigen-operators, which determine the relaxation channels underlying the Mpemba effect~(\S\,\ref{Sec:Spectral_Decompose}). Finally, we derive the condition for the Mpemba effect.
\end{quote}

\tableofcontents

\begin{widetext}

\section{\label{Sec:Derivation_Master_Equation}Derivation of the exact non-Markovian master equation}
In this section, we provide further quantitative details towards the Feynman--Vernon influence functional approach by establishing a coherent-state representation of the total system and formulating the resultant path integrals. We then show that the stationary phase evaluation of the actions, which is exact since the actions are quadratic, yields systems of integrodifferential equations that are given by Eqs.~(\textcolor{blue}{1})--(\textcolor{blue}{3}) of the main text. Finally, we derive an exact non-Markovian master equation~(namely, Eq.~(\textcolor{blue}{6}) of the main text). This section is organized as follows: in \S~\ref{Sec:Coherent_State_Representation}, we provide the coherent-state representation of the total system. We provide details of the Feynman--Vernon influence functional formalism in \S~\ref{Sec:Feynman_Vernon}, calculate the effective excitonic propagator in \S~\ref{Sec:Effective_propagator}, and we derive the exact non-Markovian master equation in \S~\ref{Sec:Exact_Master_Equation}.

\subsection{\label{Sec:Coherent_State_Representation} Coherent space representation of the total system}

\subsubsection{Total Hamiltonian}
In this section, to keep the supplementary information self-consistent, we review the total Hamiltonian formalism outlined in the text. Our scheme comprises a driven excitonic system interacting with a bosonic thermal bath. The system can be quantitatively modeled using the system Hamiltonian \(H_\mathrm{S}\), bath Hamiltonian \(H_\mathrm{B}\), and interaction Hamiltonian \(H_\mathrm{I}\). In particular, we express the total Hamiltonian as
\begin{equation}
    H=H_\mathrm{S}+H_\mathrm{B}+H_\mathrm{I}.
\end{equation}

The exciton has transition frequency \(\omega_\mathrm{X}\), with ground state \(\ket{0}\) (energy \(0\)) and single-exciton state \(\ket{1}\) (energy \(\hbar\omega_\mathrm{X}\)). We further assume that the exciton is driven by a classical external field whose strength and central frequencies are \(\Omega_\mathrm{L}^0\) and \(\omega_\mathrm{L}\), respectively. In the frame rotating with \(\omega_\mathrm{L}\), the system Hamiltonian is
\begin{equation}
    \hat{H}_{S}=\Delta_\mathrm{L} b^\dagger b+\Omega_\mathrm{L}(t)(b^\dagger+b),
    \label{eq:HS}
\end{equation}
where \(\Delta_{\rm L}=\omega_{\rm X} - \omega_{\rm L}\) is the exciton--drive detuning. Here \(b\)~(\(b^\dagger\)) is the excitonic annihilation~(creation) operator. In the low-density limit, the exciton is treated as a boson~\cite{PhysRev.112.1555, RevModPhys.82.1489}, with \(\ket{0}\) the exciton vacuum and \(\ket{1} \equiv b^\dagger \ket{0}\) the single-exciton state. The bath Hamiltonian, on the other hand, is
\begin{equation}
H_\mathrm{B}=\sum_{k}\Delta_{k}a_{k}^{\dagger}a_{k},
    \label{eq:HB}
\end{equation}
with \(a_{k}\)~(\(a_{k}^\dagger\)) representing the annihilation~(creation) of the \(k\)th bath mode, respectively. Finally, using the rotating-wave approximation, we then write the interaction Hamiltonian as
\begin{equation}
    H_\mathrm{I}=\sum_{k}\left(g_{k}b^\dagger\hat{a}_{k}+g_{k}^{*}b\hat{a}_{k}^{\dagger}\right).
    \label{eq:HI}
\end{equation}
This form conserves the total excitation number in the absence of the coherent drive. It is appropriate when counter-rotating processes oscillate rapidly compared with the relevant system--bath timescales.

\subsubsection{Coherent-space representation of the total Hamiltonian and the Hilbert space}
To derive a coherent-state representation of the path integral, we need to introduce bosonic coherent states for both bath modes and the exciton~\cite{RevModPhys.62.867}. For each bosonic bath mode, we have
\begin{equation}
    \ket{z_k}=\exp\left(z_k \hat{a}_{k}^{\dagger}\right)\ket{0_k},
\end{equation}
where \(z_k\)~(\(\bar{z}_k\)) is complex~(complex conjugate) bosonic coherent-state variable. We then express the multi-mode bath coherent state as \(\ket{\mathbf{z}}=\prod_k \ket{z_k}\). The operator form corresponding to these bosonic states are \(a_k\ket{\mathbf{z}}=z_k\ket{\mathbf{z}}\), non-normalized inner product of them are
\begin{equation}
    \braket{\mathbf{z}'|\mathbf{z}}=\exp\left(\sum_k z_k^{\prime *}z_k\right),
    \label{Eq:Coherent_inner}
\end{equation}
and the identity operator shall be written as
\begin{equation}
    \mathbb{I}_\mathrm{B}=\int d\mu(\mathbf{z})\,\ket{\mathbf{z}}\bra{\mathbf{z}}, \qquad d\mu(\mathbf{z})=\prod_k e^{-\bar z_k z_k} \frac{d^2z_k}{\pi}.
    \label{Normalization_bath_Bosonic_Coherent}
\end{equation}

To represent the exciton as a coherent state, we use the bosonic commutation relations and statistics developed in Refs.~\cite{PhysRev.112.1555,RevModPhys.82.1489}. We introduce excitonic variables $\zeta$ and $\bar{\zeta}$, consider the exciton ground state as the corresponding state to a vacuum coherent state~(\(\ket{0}\)), and define the unnormalized coherent state as
\begin{equation}
    \ket{\zeta}=\exp\left(b^\dagger\zeta\right)\ket{0}.
    \label{Exciton_Coherent}
\end{equation}
Since \(b\) is bosonic, expanding Eq.~\eqref{Exciton_Coherent} in the exciton Fock basis gives 
\begin{equation}
    \ket{\zeta} = \sum_{n=0}^{\infty} \frac{\zeta^n}{\sqrt{n!}} \ket{n}
\end{equation}
with \(b^\dagger\ket{0}=\ket{1}\). We thereby express the inner product of these unnormalized coherent states as the following overlap
\begin{equation}
    \braket{\zeta|\zeta'}=\exp\left(\bar{\zeta}\zeta'\right).
    \label{Exciton_InnerProduct}
\end{equation}
The excitonic coherent-state representation \eqref{Exciton_Coherent}, together with the bosonic structured bath, enables the development of an exact, non-perturbative Feynman path integral formalism to analyze the temporal evolution of the excitonic state and investigate the Mpemba effect. We emphasize that this construction relies on the bosonic commutation relation of the exciton,
\begin{equation}
    [b, b^\dagger] = 1,
    \label{Eq:Bosonic_Commutation}
\end{equation}
which holds in the low-density regime, where the exciton occupation is small, and corrections from the fermionic constituents can be neglected. Then, similar to \eqref{Normalization_bath_Bosonic_Coherent}, we express the resolution of the identity for the excitonic state \eqref{Exciton_Coherent} as
\begin{equation}
    \mathbb{I}_\mathrm{S}=\int d\phi(\zeta)\,\ket{\zeta}\bra{\zeta},\quad d\phi(\zeta)=\frac{d^2\zeta}{\pi}e^{-\bar{\zeta}\zeta}
    \label{Normalization_Bosonic_Coherent}
\end{equation}

Now we write the total system-bath Hilbert space as
\begin{equation}
    \ket{\mathbf{z},\zeta}=\ket{\mathbf{z}}\otimes \ket{\zeta}.
    \label{Eq:Total_State_Vector}
\end{equation}
Most of the quantum features of the hybridized state, such as the inner product and operator form, can be written from the equations outlined above; for instance, the identity operator corresponding to the exciton--bath Hilbert space is
\begin{equation}
    \mathbb{I}=\int d\mu(\mathbf{z})\,d\phi(\zeta)\ket{\mathbf{z},\zeta}\bra{\mathbf{z},\zeta}.
    \label{Identity_Hybrid_State}
\end{equation}
Using these equations, we can represent the total Hamiltonian of the system as
\begin{equation}
    H(\bar{\mathbf z},\bar\zeta;\mathbf z,\zeta)=\frac{\bra{\bar{\mathbf z},\bar\zeta}\hat H\ket{\mathbf z,\zeta}}{\braket{\bar{\mathbf z},\bar\zeta|\mathbf z,\zeta}},
\end{equation}
from which we introduce the coherent-space representation of the system, bath and interaction Hamiltonians as
\begin{align}
    H_\mathrm{S}(\bar\zeta,\zeta)&= \Delta_\mathrm{L}\,\bar\zeta\zeta + \Omega_{\rm L}(t)(\bar\zeta+\zeta),\\
    H_\mathrm{B}(\bar{\mathbf z},\mathbf z) &= \sum_k \Delta_k\,\bar z_k z_k,\\
    H_I(\bar{\mathbf z},\mathbf z,\bar\zeta,\zeta)&= \sum_k \left(g_k\bar\zeta z_k+g_k^{*}\bar z_k\zeta\right).
\end{align}

\subsection{\label{Sec:Feynman_Vernon} Feynman-Vernon influence functional formalism}
In this section, we derive the general expression of the Feynman-Vernon influence functional for the interaction outlined in \S~\ref{Sec:Coherent_State_Representation}. First, we briefly overview the open-quantum system framework developed for calculating the density matrix of the total system~(\(\rho_\mathrm{T}(t)\)). This can be achieved by solving the Liouville equation of motion \(\partial_t\rho_\mathrm{T}(t)=-(\mathrm{i}/\hbar)[H,\rho_\mathrm{T}(t)]\), with \(\rho_\mathrm{T}(t)\) representing the density matrix of the total system. Defining the time-evolution operator \(U(t)=\mathcal{T}\exp\{-(\mathrm{i}/\hbar)\int_0^t d\tau\,H(\tau)\}\), with \(\mathcal{T}\) the time-ordering operator, this equation has the formal solution
\begin{equation}
    \rho_\mathrm{T}(t)=U(t)\,\rho_\mathrm{T}(0)\,U^\dagger(t).
\end{equation}
We use \eqref{Eq:Total_State_Vector} to identify the initial state of the total system as
\begin{equation}
    \rho_\mathrm{T}(0)=\rho_\mathrm{S}(0)\otimes \rho_\mathrm{B},
\end{equation}
where \(\rho_\mathrm{S}(0)\) and \(\rho_\mathrm{B}\) represents the initial exciton and bath states, respectively. We then obtain the reduced exciton density matrix by performing an exact trace over all bath states,
\begin{equation}
    \rho_\mathrm{S}(t)=\mathrm{Tr}_\mathrm{B}\{\rho_\mathrm{T}(t)\},
    \label{General_Trace_Bath}
\end{equation}
from which, we achieve the state of the system \(\rho_\mathrm{S}(\bar{\zeta}_\mathrm{f},\zeta_\mathrm{f}';t):=\braket{\zeta_\mathrm{f}|\rho_\mathrm{S}(t)|\zeta_\mathrm{f}'}\) as
\begin{equation}
    \rho_\mathrm{S}(\bar\zeta_{\mathrm{f}},\zeta'_{\mathrm{f}};t)=\int d\mu(\mathbf z_{\mathrm{f}})\,\bra{\zeta_\mathrm{f},\mathbf z_\mathrm{f}}\rho_\mathrm{T}(t)\ket{\zeta'_{\mathrm{f}},\mathbf z_{\mathrm{f}}},
    \label{Eq:System_State_First}
\end{equation}
where \(\mathbf z_\mathrm{f}\), \(\zeta_\mathrm{f}\) denotes the bath states and system states at a final time \(t\), respectively, and the prime denotes the backward paths~\cite{RevModPhys.62.867}. To achieve the exciton dynamics, we perform integration over all paths from initial state \(i\) to final state \(f\), which can be done by inserting the identity operator \eqref{Identity_Hybrid_State} into \eqref{Eq:System_State_First}. We then achieve
\begin{align}
    \rho_\mathrm{S}(\bar\zeta_f,\zeta_f';t)=\int d\phi(\zeta_i)\, d\phi(\zeta'_i)\,\mathcal{J}(\bar\zeta_f,\zeta_f';t\mid \bar\zeta_i,\zeta_i';0)\rho_\mathrm{S}(\bar\zeta_i,\zeta_i';0),
      \label{rho_system_first}
\end{align}
for \(\mathcal{J}\), the reduced propagator of the system, which contains all integration over bath states through the Feynman-Vernon influence functional. According to \eqref{rho_system_first}, \(\mathcal{J}\), namely, the propagator, connects the initial exciton to the final exciton states after the bath degrees of freedom have been integrated out. We express \(\mathcal{J}\) as a double path integral over the forward and backward exciton paths as
\begin{equation}
    \mathcal{J}(\bar\zeta_f,\zeta_f';t\mid \bar\zeta_i,\zeta_i';0)
    =\int \mathcal D^2\zeta\,\mathcal D^2\zeta'
    \exp\left\{\mathrm{i}\left[S_\mathrm{S}(\bar\zeta,\zeta)-S_\mathrm{S}^*(\bar\zeta',\zeta')\right]\right\}
    F[\bar\zeta,\zeta;\bar\zeta',\zeta'],
    \label{Eq:reduced_propagator}
\end{equation}
where \(S_\mathrm{S}(\cdot)\)~(\(S_\mathrm{S}^*(\cdot)\)) is the system action for the forward~(backward) path and \(F[\cdot]\) is the Feynman--Vernon influence functional~\cite{FEYNMAN2000547}. It contains the full effect of the bath on the exciton: the path $(\bar\zeta,\zeta)$ describes the forward evolution, while the primed excitonic variables $(\bar\zeta',\zeta')$ describe the backward evolution. Inserting \eqref{Eq:reduced_propagator} into \eqref{rho_system_first}, we immediately obtain the general form of the Feynman-Vernon influence functional term as
\begin{align}
    F[\bar\zeta,\zeta;\bar\zeta',\zeta']=&\int d\mu(\mathbf z_\mathrm{f})\,d\mu(\mathbf z_\mathrm{i})\,d\mu(\mathbf z_\mathrm{i}')\,\rho_\mathrm{B}(\bar{\mathbf z}_\mathrm{i},\mathbf z_\mathrm{i}';0)\int\mathcal{D}^2\mathbf z\,\mathcal{D}^2\mathbf z'\nonumber\\
    &\times\exp\left\{\mathrm{i}\left[S_\mathrm{B}[\bar{\mathbf z},\mathbf z]+S_\mathrm{I}[\bar{\mathbf z},\mathbf z;\bar\zeta,\zeta]-S_\mathrm{B}^*[\bar{\mathbf z}',\mathbf z']
      -S_\mathrm{I}^*[\bar{\mathbf z}',\mathbf z';\bar\zeta',\zeta']\right]\right\},
      \label{Eq:Feynman_Vernon}
\end{align}
where the forward (backward) bath path starts from \(\bf z_\mathrm{i}\) (\(\bf z_\mathrm{i}'\)) at $\tau=0$, and both paths end at the same point $\bf z_\mathrm{f}$ at $\tau=t$, as required by the trace over the bath.

We now explicitly calculate the bath and system actions in Eq.~\eqref{Eq:Feynman_Vernon}, for both forward and backward cases. In particular, for the forward bath action, we write the \(k\)th total action component of the forward path 
\begin{equation*}
    S_{\mathrm{f}k}[\bar{\mathbf{z}},\mathbf{z};\bar\zeta,\zeta]:=S_\mathrm{B}(\bar{\mathbf z},\mathbf z)+S_\mathrm{I}(\bar{\mathbf z},\mathbf z;\bar\zeta,\zeta)    
\end{equation*}
as
\begin{equation}
   S_{\mathrm{f}k}[\bar{\mathbf{z}},\mathbf{z};\bar\zeta,\zeta]=-\mathrm{i}\bar{z}_{\mathrm{f}k}z_k(t)+\int_0^td\tau\left(\mathrm{i}\bar{z}_k(\tau)\partial_{\tau}z_k(\tau)-\left[\Delta_k\bar{z}_k(\tau)z_k(\tau)+g_k\bar{\zeta}(\tau)z_k(\tau)+g_k^*\zeta(\tau)\bar{z}_k(\tau)\right]\right),
   \label{Eq:Total_Action_Forward}
\end{equation}
with boundary conditions \(z_k(0)=z_{\mathrm{i}k}\) and \(\bar z_k(t)=\bar z_{\mathrm{f}k}\). The first term is the boundary term arising from the overlap of the unnormalized coherent states at the final time.

Using the backward propagator \(\braket{z'_\mathrm{i}|\exp\{\mathrm{i}(H_\mathrm{B}+H_\mathrm{I})t\}|z_\mathrm{f}}\), partitioning the time as \(t=N\varepsilon\) and making use of the coherent-state identity operator for the \(N-1\) times, and calculating the resultant path integral, we immediately obtain the total action of the backward path as
\begin{equation}
   S_{\mathrm{b}k}^*[\bar{\mathbf{z}}',\mathbf{z}';\bar\zeta',\zeta']:=\mathrm{i}\bar{z}'_{\mathrm{i}k}z'_k(0)+\int_0^td\tau\left(\mathrm{i}\bar{z}'_k(\tau)\partial_{\tau}z'_k(\tau)-\left[\Delta_k\bar{z}'_k(\tau)z'_k(\tau)+g_k\bar{\zeta}'(\tau)z'_k(\tau)+g_k^*\zeta'(\tau)\bar{z}'_k(\tau)\right]\right),
   \label{Eq:Total_Action_Backward}
\end{equation}
with boundary conditions \(\bar z'_k(0)=\bar z'_{\mathrm{i}k}\) and \(z'_k(t)=z_{\mathrm{f}k}\).
Since these actions are quadratic, we obtain the path integrals explicitly using stationary phase; namely, we find the equation of motion for the bosons by setting \(\delta S_{\mathrm{f}k}[\bar{\mathbf{z}},\mathbf{z};\bar\zeta,\zeta]/\delta\bar{z}_k(\tau)=0\) and \(\delta S_{\mathrm{b}k}[\bar{\mathbf{z}}',\mathbf{z}';\bar\zeta',\zeta']/\delta\bar{z}'_k(\tau)=0\). From the forward stationary phase condition, namely, using Eq.~\eqref{Eq:Total_Action_Forward}, we obtain 
\begin{equation}
    \partial_\tau z_k(\tau)+\mathrm{i}\Delta_kz_k(\tau)+\mathrm{i}g^*_k\zeta(\tau)=0,
    \label{Eq:Forward_Boson_EOM}
\end{equation}
while using Eq.~\eqref{Eq:Total_Action_Backward} together with the stationary phase condition, we achieve the equation of motion for the backward path as
\begin{equation}
    \partial_\tau z'_k(\tau)+\mathrm{i}\Delta_kz'_k(\tau)+\mathrm{i}g^*_k\zeta'(\tau)=0.
    \label{Eq:Backward_Boson_EOM}
\end{equation}

We use Eqs.~\eqref{Eq:Forward_Boson_EOM} and \eqref{Eq:Backward_Boson_EOM} to simplify forward and backward action terms, leading to the calculation of the Feynman-Vernon influence functional. To this aim, we multiply Eq.~\eqref{Eq:Forward_Boson_EOM} by \(\mathrm{i}\bar{z}_k(\tau)\) and substitute the resultant equation into the kinetic term of \eqref{Eq:Total_Action_Forward}; the terms proportional to \(\Delta_k\) and \(g_k^*\) then cancel, and we achieve
\begin{equation}
    S_{\mathrm{f}k}[\bar{\mathbf{z}},\mathbf{z};\bar\zeta,\zeta]=-\mathrm{i}\bar{z}_{\mathrm{f}k}z_k(t)-g_k\int_0^td\tau\, z_k(\tau)\bar{\zeta}(\tau). 
    \label{Eq:Action_Forward_Boson_final}
\end{equation}
Similarly, by multiplying Eq.~\eqref{Eq:Backward_Boson_EOM} with \(\mathrm{i}\bar{z}'_k(\tau)\) and plugging into the kinetic term of Eq.~\eqref{Eq:Total_Action_Backward}, we achieve
\begin{equation}
    S_{\mathrm{b}k}^*[\bar{\mathbf{z}}',\mathbf{z}';\bar\zeta',\zeta']=\mathrm{i}\bar{z}'_{\mathrm{i}k}z'_k(0)-g_k\int_0^td\tau z'_k(\tau)\bar{\zeta}'(\tau).
    \label{Eq:Action_Backward_Boson_final}
\end{equation}
In Eqs.~\eqref{Eq:Action_Forward_Boson_final} and \eqref{Eq:Action_Backward_Boson_final}, \(z_k(t)\), \(z'_k(0)\), \(z'_k(\tau)\) are bosonic states at different times that can be achieved by solving Eqs.~\eqref{Eq:Forward_Boson_EOM} and \eqref{Eq:Backward_Boson_EOM}. Explicitly, we achieve them by formally integrating Eqs.~\eqref{Eq:Forward_Boson_EOM} and \eqref{Eq:Backward_Boson_EOM}, which is written in the following form
\begin{align}
    z_k(\tau)&=z_{\mathrm{i}k}e^{-\mathrm{i}\Delta_k\tau}-\mathrm{i}g^*_k\int_0^\tau d\tau' e^{-\mathrm{i}\Delta_k(\tau-\tau')}\zeta(\tau'),\label{Eq:z_k_Integral}\\
    z'_k(\tau)&=z_{\mathrm{f}k}e^{-\mathrm{i}\Delta_k(\tau-t)}+\mathrm{i}g^*_k\int_\tau^t d\tau' e^{-\mathrm{i}\Delta_k(\tau-\tau')}\zeta'(\tau').
    \label{Eq:z_k_prime_Integral}
\end{align}
After substituting \(z_k(\tau)\), \(z_k(t)\), \(z'_k(0)\) and \(z'_k(\tau)\) from Eqs.~\eqref{Eq:z_k_Integral} and \eqref{Eq:z_k_prime_Integral}, we then achieve the total forward and backward actions as
\begin{align}
    S_{\mathrm{f}}[\bar{\mathbf{z}},\mathbf{z};\bar\zeta,\zeta]=& \sum_k \Big(-\mathrm{i}\bar{z}_{\mathrm{f}k}z_{\mathrm{i}k}e^{-\mathrm{i}\Delta_k t}-g_k^*\bar{z}_{\mathrm{f}k}\int_0^t d\tau'\,e^{-\mathrm{i}\Delta_k(t-\tau')}\zeta(\tau')\nonumber\\&-g_k z_{\mathrm{i}k}\int_0^t d\tau\,e^{-\mathrm{i}\Delta_k\tau}\bar{\zeta}(\tau)+\mathrm{i}|g_k|^2\int_0^t d\tau\int_0^\tau d\tau'\,e^{-\mathrm{i}\Delta_k(\tau-\tau')}\zeta(\tau')\bar{\zeta}(\tau)\Big),
    \label{Eq:Forward_Action_FinalForm}\\
    S_{\mathrm{b}}^*[\bar{\mathbf{z}}',\mathbf{z}';\bar\zeta',\zeta']=& \sum_k \Big(\mathrm{i}\bar{z}'_{\mathrm{i}k}z_{\mathrm{f}k}e^{\mathrm{i}\Delta_k t}-g_k^*\bar{z}'_{\mathrm{i}k}\int_0^t d\tau'\,e^{\mathrm{i}\Delta_k\tau'}\zeta'(\tau')\nonumber\\&-g_k z_{\mathrm{f}k}\int_0^t d\tau\,\bar{\zeta}'(\tau)e^{-\mathrm{i}\Delta_k(\tau-t)}-\mathrm{i}|g_k|^2\int_0^t d\tau\int_\tau^t d\tau'\,e^{-\mathrm{i}\Delta_k(\tau-\tau')}\bar{\zeta}'(\tau)\zeta'(\tau')\Big).
    \label{Eq:Backward_Action_FinalForm}
\end{align}

Finally, to calculate the Feynman--Vernon functional influence using the path integral formalism, we have to determine the coherent-state matrix element of the thermal-bath state
\begin{equation}
    \rho_\mathrm{B}(\bar{\mathbf{z}}_\mathrm{i},\mathbf{z}'_\mathrm{i};0):=\braket{\mathbf{z}_\mathrm{i}|\rho_\mathrm{B}|\mathbf{z}'_\mathrm{i}}.
    \label{Eq:Initial_Bath_State}
\end{equation}
To this aim, we consider the bath density matrix as \(\rho_\mathrm{B}:=Z_\mathrm{B}^{-1}\exp\{-\beta H_\mathrm{B}^{(0)}\}\)~(\(H_\mathrm{B}^{(0)}:=\sum_k \hbar\omega_ka^\dagger_ka_k\)); for \(Z_\mathrm{B}=\mathrm{Tr}_\mathrm{B}[\exp\{-\beta H_\mathrm{B}^{(0)}\}]\) the partition function. Substituting this equation into \eqref{Eq:Initial_Bath_State} and exploiting the definition of the coherent state \(\ket{\mathbf{z}_k}=\sum_{l=0}^\infty(z_k^l/\sqrt{l!})\ket{l}\), we obtain the \(k\)-th mode of the bosonic state as
\begin{equation}
   \rho_{\mathrm{B}k}(\bar z_{k\mathrm{i}},z'_{k\mathrm{i}})=\frac{1}{Z_{\mathrm{B}k}}\sum_{l,l'=0}^\infty \frac{(\bar{z}_{k\mathrm{i}})^l(z'_{k\mathrm{i}})^{l'}}{\sqrt{l!\,l'!}}\braket{l|e^{-\beta\hbar\omega_ka^\dagger_ka_k}|l'}, 
\end{equation}
which, upon the use of \(e^{-\beta\hbar\omega_k a^\dagger_ka_k}\ket{l}=e^{-l\beta\hbar\omega_k}\ket{l}\) and \(Z_{\mathrm{B}k}=(1-e^{-\beta\hbar\omega_k})^{-1}\), can be simplified as
\begin{equation}
    \rho_{\mathrm{B}k}(\bar z_{k\mathrm{i}},z'_{k\mathrm{i}})=\left[1-e^{-\beta\hbar\omega_k}\right]\exp\{\bar{z}_{k\mathrm{i}}z'_{k\mathrm{i}}e^{-\beta\hbar\omega_k}\}.
    \label{Eq:Final_Thermal_State}
\end{equation}
Substituting Eqs.~\eqref{Eq:Forward_Action_FinalForm}, \eqref{Eq:Backward_Action_FinalForm} and \eqref{Eq:Final_Thermal_State} into Eq.~\eqref{Eq:Feynman_Vernon}, we can calculate the Feynman-Vernon influence functional term. To perform the integration, we rewrite the normalization weights of the coherent state already included in \(d\mu(\cdot)\) and \(d\phi(\cdot)\), namely, \(\exp\{-\bar{z}_{k\mathrm{f}}z_{k\mathrm{f}}-\bar{z}_{k\mathrm{i}}z_{k\mathrm{i}}-\bar{z}'_{k\mathrm{i}}z'_{k\mathrm{i}}\}\)~[note that \(\exp\{-\bar{z}_{k\mathrm{i}}z_{k\mathrm{i}}-\bar{z}'_{k\mathrm{i}}z'_{k\mathrm{i}}\}\) originates from the unnormalized coherent-state representation we used to characterize the thermal bath]. After rearranging the expressions in Eq.~\eqref{Eq:Feynman_Vernon} and collecting the terms proportional to \(\bar{z}_{k\mathrm{f}},z_{k\mathrm{f}}\), we obtain a quadratic expression in the general form of \(\exp\{-\bar{z}_{k\mathrm{f}}z_{k\mathrm{f}}+\mathcal{X}\bar{z}_{k\mathrm{f}}+\mathcal{Y}z_{k\mathrm{f}}\}\), with
\begin{align*}
    \mathcal{X}&=z_{\mathrm{i}k}e^{-\mathrm{i}\Delta_kt}-\mathrm{i}g^*_k\int_0^td\tau e^{-\mathrm{i}\Delta_k(t-\tau)}\zeta(\tau),\\
    \mathcal{Y}&=\bar{z}'_{\mathrm{i}k}e^{\mathrm{i}\Delta_kt}+\mathrm{i}g_k\int_0^td\tau e^{-\mathrm{i}\Delta_k(\tau-t)}\bar{\zeta}'(\tau),
\end{align*}
whose integration can be performed using $\int (d^2 z/\pi)\, \exp\{-\bar z z + \mathcal{X}\bar z + \mathcal{Y} z\} = e^{\mathcal{X}\mathcal{Y}}$. 

Similarly, we can perform integration over \(z'_{k\mathrm{i}},~\bar{z}'_{{k\mathrm{i}}}\), and then over \(z_{k\mathrm{i}},~\bar{z}_{{k\mathrm{i}}}\). In these integrations, terms proportional to \(|g_k|^2\) do not affect the integration over bath states, since they relate to excitonic states and can be factored out of the bath-state path integral. We obtain the thermal part of the Feynman-Vernon influence functional as
\begin{equation}
    F_\mathrm{th}[\bar{\zeta},\zeta; \bar{\zeta}',\zeta']=\exp\left\{\sum_k\frac{U_kV_k}{1-e^{-\beta\hbar\omega_k}}\right\}
    \label{Eq:Thermal_Feynman_first}
\end{equation}
with
\begin{align*}
    U_k&=\mathrm{i}g^*_ke^{-\beta\hbar\omega_k}\int_0^td\tau e^{\mathrm{i}\Delta_k\tau}\left[\zeta'(\tau)-\zeta(\tau)\right],\\
    V_k&=\mathrm{i}g_k\int_0^td\tau' e^{-\mathrm{i}\Delta_k\tau'}\left[\bar{\zeta}'(\tau')-\bar{\zeta}(\tau')\right].  
\end{align*}
We then write other terms~(proportional to \(|g_k|^2\)), implying the zero-temperature bath inclusion, as
\begin{align}
    F_0[\bar{\zeta},\zeta; \bar{\zeta}',\zeta']&=\exp\bigg\{\sum_k\Big(-|g_k|^2\int_0^td\tau\int_0^\tau d\tau'\bar{\zeta}(\tau)\zeta(\tau')e^{-\mathrm{i}\Delta_k(\tau-\tau')}-|g_k|^2\int_0^td\tau\int_\tau^t d\tau'\bar{\zeta}'(\tau)\zeta'(\tau')e^{-\mathrm{i}\Delta_k(\tau-\tau')}\nonumber\\&+|g_k|^2\int_0^td\tau\int_0^\tau d\tau'\bar{\zeta}'(\tau)\zeta(\tau')e^{-\mathrm{i}\Delta_k(\tau-\tau')}+|g_k|^2\int_0^td\tau\int_\tau^t d\tau'\bar{\zeta}'(\tau)\zeta(\tau')e^{-\mathrm{i}\Delta_k(\tau-\tau')}\Big)\bigg\},
    \label{Eq:Feynman_Free_Space}
\end{align}
which, upon rewriting the future integration~(second term of Eq.~\eqref{Eq:Feynman_Free_Space}) in terms of the past path integration~[by employ mapping \(\tau\mapsto\tau'\), \(\tau'\mapsto\tau\), and \(\int_0^td\tau\int_\tau^td\tau'\mapsto\int_0^td\tau\int_0^\tau d\tau'\)], can be written in the following form
\begin{align}
    F_0[\bar{\zeta},\zeta; \bar{\zeta'},\zeta']&=\exp\bigg\{\sum_k\Big(|g_k|^2\int_0^td\tau\int_0^\tau d\tau'\zeta(\tau')\left[\bar{\zeta}'(\tau)-\bar{\zeta}(\tau)\right]e^{-\mathrm{i}\Delta_k(\tau-\tau')}\nonumber\\&+|g_k|^2\int_0^td\tau\int_0^\tau d\tau'\bar{\zeta}'(\tau')\left[\zeta(\tau)-\zeta'(\tau)\right]e^{\mathrm{i}\Delta_k(\tau-\tau')}\Big)\bigg\}.
    \label{Eq:Feynman_Free_Space_Last}
\end{align}
We can now represent the final expression of the Feynman-Vernon influence functional, Eq.~\eqref{Eq:Feynman_Vernon}. To this aim, we define \(n_k:=[e^{\beta\hbar\omega_k}-1]^{-1}\) as the boson occupation of the thermal state, and
\begin{equation*}
    \tilde{f}_k(\tau-\tau')=n_k|g_k|^2e^{-\mathrm{i}\Delta_k(\tau-\tau')},
\end{equation*}
to rewrite Eq.~\eqref{Eq:Thermal_Feynman_first} as
\begin{equation}
    F_{\rm th}[\bar\zeta,\zeta;\bar\zeta',\zeta'] = \exp\Big\{-\sum_k \int_0^t d\tau \int_0^t d\tau'\, \left[\bar\zeta'(\tau) - \bar\zeta(\tau)\right]\, \tilde f_k(\tau-\tau')\, \left[\zeta'(\tau') - \zeta(\tau')\right] \Big\}.
\end{equation}
Similarly, by defining \(f_k(\tau-\tau')=|g_k|^2e^{-\mathrm{i}\Delta_k(\tau-\tau')}\) and plugging into \eqref{Eq:Feynman_Free_Space_Last}, we achieve the final expression of the Feynman-Vernon influence functional as 
\begin{align}
    F[\bar{\zeta},\zeta; \bar{\zeta}',\zeta']&=\exp\bigg\{\sum_k\Big(\int_0^td\tau\int_0^\tau d\tau'\Big[f_k(\tau-\tau')\zeta(\tau')\left[\bar{\zeta}'(\tau)-\bar{\zeta}(\tau)\right]+f^*_k(\tau-\tau')\bar{\zeta}'(\tau')\left[\zeta(\tau)-\zeta'(\tau)\right]\Big]\nonumber\\&-\int_0^td\tau\int_0^t d\tau' \left[\zeta'(\tau)-\zeta(\tau)\right]\tilde{f}_k(\tau'-\tau)\left[\bar{\zeta}'(\tau')-\bar{\zeta}(\tau')\right]\Big)\bigg\}.
    \label{Eq:Feynman_Vernon_Main}
\end{align}

Equation \eqref{Eq:Feynman_Vernon_Main} is the main result of this section, which is valid for an exciton interacting with a bath with arbitrary coupling strengths. As is evident, bath thermalization is included in the Feynman-Vernon influence functional through an additional term, proportional to the \(\tilde{f}_k(\tau-\tau')\) memory kernel. In this work, we express coupling strengths in terms of the spectral density $J(\omega)=\sum_k|g_k|^2\delta(\omega-\omega_k)$ of the bath as follows:
\begin{align*}
    \sum_kf_k(\tau-\tau')&\mapsto\int_{0}^{\infty} d\omega\, J(\omega)e^{-\mathrm{i}(\omega-\omega_\mathrm{L})(\tau-\tau')},\\
    \sum_k\tilde{f}_k(\tau-\tau')&\mapsto\int_{0}^{\infty} d\omega\, n(\omega)J(\omega)e^{-\mathrm{i}(\omega-\omega_\mathrm{L})(\tau-\tau')},
\end{align*}
where $n(\omega)=[e^{\beta\hbar\omega}-1]^{-1}$ is the Bose--Einstein distribution.

\subsection{\label{Sec:Effective_propagator}Calculation of the effective propagating function}
In this section, we use the Feynman-- Vernon influence functional, Eq.~\eqref{Eq:Feynman_Vernon_Main}, to calculate the effective propagator of the exciton given by Eq.~\eqref{Eq:reduced_propagator}. We note that in our quantitative steps throughout the section, without loss of generality and to save space, we represent time derivatives by putting a dot on the excitonic variables. To initiate quantitative description, we write the forward action of the exciton as
\begin{equation}
    S_\mathrm{S}[\bar{\zeta},\zeta]= -\frac{\mathrm{i}}{2}\left[\bar{\zeta}_\mathrm{f}\,\zeta(t)+\bar{\zeta}(t_0)\,\zeta_\mathrm{i}\right]+ \int_0^t \mathrm{d}\tau \left[\frac{\mathrm{i}}{2}\left(\bar{\zeta}(\tau)\,\dot{\zeta}(\tau)-\dot{\bar{\zeta}}(\tau)\,\zeta(\tau)\right)-H_\mathrm{S}(\bar{\zeta},\zeta)\right],
    \label{Eq:Forward_Action_exciton}
\end{equation}
and the backward action as
\begin{equation}
    S^*_{\rm S}[\bar\zeta',\zeta'] = \frac{\mathrm{i}}{2}\left[\bar\zeta'(t)\,\zeta'_f + \bar\zeta'_\mathrm{i}\,\zeta'(t_0)\right] + \int_{t_0}^t d\tau \left[\frac{\mathrm{i}}{2}\big(\bar\zeta'(\tau)\dot\zeta'(\tau) - \dot{\bar\zeta}'(\tau)\zeta'(\tau)\big) - H_{\rm S}(\bar\zeta',\zeta')\right].
    \label{Eq:Backward_Action_exciton}
\end{equation}
By substituting Eqs.~\eqref{Eq:Forward_Action_exciton} and \eqref{Eq:Backward_Action_exciton}, and using the shorthand notation \(\zeta(\tau):=\zeta\) and \(\zeta'(\tau):=\zeta'\), we obtain the effective propagator of the system as
\begin{align}
    \mathcal{J}\left(\bar{\zeta}_\mathrm{f},\zeta'_\mathrm{f};t\mid\zeta_\mathrm{i},\bar{\zeta}'_\mathrm{i};0\right)&=\int \mathcal{D}^{2}\zeta\,\mathcal{D}^{2}\zeta'\,\exp\Biggl\{\frac{1}{2}\Bigl[\bar{\zeta}_f\,\zeta(t)+\bar{\zeta}(t_0)\,\zeta_\mathrm{i}+\bar{\zeta}'(t)\,\zeta'_\mathrm{f}+\bar{\zeta}'_\mathrm{i}\,\zeta'(t_0)\Bigr]-\nonumber\\ &\int_{t_0}^{t}\mathrm{d}\tau\,\left[\frac{1}{2}\left(\bar{\zeta}\dot{\zeta}-\dot{\bar{\zeta}}\zeta+\dot{\bar{\zeta}}'\zeta'-\bar{\zeta}'\dot{\zeta}'\right)+\mathrm{i}\left(H_\mathrm{S}(\bar{\zeta},\zeta)-H_\mathrm{S}(\bar{\zeta}',\zeta')\right)\right]\Biggr\}F[\bar{\zeta},\zeta;\bar{\zeta}',\zeta'].
    \label{Eq:Effective_Propagation}
\end{align}
We now use Eq.~\eqref{Eq:Effective_Propagation} together with the stationary phase condition to calculate the equation of motion for \(\zeta(t),\zeta'(t)\). 

As an exemplary case, we provide the detailed quantitative steps for the forward excitonic states; however, the backward variables can also be achieved through similar quantitative steps. We initiate our calculation by considering the Kinetic term of the forward action, namely,
\begin{equation}
    F_\zeta = \frac{1}{2}\left[\bar{\zeta}_\mathrm{f}\,\zeta(t)+\bar{\zeta}(t_0)\,\zeta_\mathrm{i}-\int_{t_0}^{t}\mathrm{d}\tau\,\left(\bar{\zeta}\dot{\zeta}-\dot{\bar{\zeta}}\zeta\right)\right].
    \label{Eq:Forward_Feynman}
\end{equation}
Substituting \(\dot{\bar{\zeta}}\zeta= d(\bar{\zeta}\zeta)/d\tau-\dot{\zeta}\bar\zeta\) into \eqref{Eq:Forward_Feynman}, perform integration over \(\int_{t_0}^t d\tau\partial_\tau(\bar{\zeta}\zeta)\) and cancel out \(\bar{\zeta}(t_0)\zeta_\mathrm{i}\), we obtain
\begin{equation}
    F_\zeta =\bar{\zeta}_\mathrm{f}\,\zeta(t)-\int_{t_0}^{t}\mathrm{d}\tau\,\bar{\zeta}\dot{\zeta}.
    \label{Eq:Simplified_Kinetic_Forward}
\end{equation}
Performing similar quantitative steps for the backward path, we achieve
\begin{equation}
    F_{\zeta'}=\bar{\zeta}'_i\,\zeta'(t_0)+\int_{t_0}^{t}\mathrm{d}\tau\,\bar{\zeta}'\dot{\zeta}'.
    \label{Eq:Simplified_Kinetic_Backward}
\end{equation}
We substitute Eqs.~\eqref{Eq:Simplified_Kinetic_Forward} and \eqref{Eq:Simplified_Kinetic_Backward} together with the system Hamiltonian \(H_\mathrm{S}(\zeta,\bar{\zeta})\) and \(H_\mathrm{S}(\zeta',\bar{\zeta}')\) to obtain the formula for the effective propagator \eqref{Eq:Effective_Propagation}. Next, we impose the stationary phase condition~(compute the derivative of the total action with respect to \((\bar{\zeta},\bar{\zeta}')\)) to achieve the equation of motion for the forward and backward paths as
\begin{align}
    \dot{\zeta}+\mathrm{i}\left[\Delta_\mathrm{L}\,\zeta(\tau)+\Omega_\mathrm{L}(\tau)\right]+\int_{t_0}^{\tau}\mathrm{d}\tau'\,f(\tau-\tau')\,\zeta(\tau') -\int_{t_0}^{t}\mathrm{d}\tau'\,\tilde{f}(\tau-\tau')\left[\zeta'(\tau')-\zeta(\tau')\right]&=0,
    \label{Eq:Equation_of_Motion_Exciton_Forward}\\
    \dot{\zeta}'+\mathrm{i}\left[\Delta_\mathrm{L}\,\zeta'(\tau)+\Omega_\mathrm{L}(\tau)\right]+\int_{t_0}^{t}\mathrm{d}\tau'\,
   f(\tau-\tau')\,\zeta(\tau')-\int_{\tau}^{t}\mathrm{d}\tau'\,f(\tau-\tau')\,\zeta'(\tau')-\int_{t_0}^{t}\mathrm{d}\tau'\,\tilde{f}(\tau-\tau')\left[\zeta'(\tau')-\zeta(\tau')\right]&=0.
   \label{Eq:Equation_of_Motion_Exciton_Backward}
\end{align}
We note that the effective propagator \(\mathcal{J}(\cdot)\) can be simplified with multiplying Eq.~\eqref{Eq:Equation_of_Motion_Exciton_Forward} by \(\bar{\zeta}\) and Eq.~\eqref{Eq:Equation_of_Motion_Exciton_Backward} by \(\bar{\zeta}'\) and substitute the resultant equation into \eqref{Eq:Effective_Propagation}. In particular, we express the final form of the propagator as 
\begin{equation}
    \mathcal{J}\left(\bar{\zeta}_\mathrm{f},\zeta'_\mathrm{f};t\mid\zeta_\mathrm{i},\bar{\zeta}'_\mathrm{i};0\right)=\mathcal{A}(t)\exp\Big\{\bar{\zeta}_\mathrm{f}\zeta(t)+\bar{\zeta}'_\mathrm{i}\zeta'(t_0)+\mathrm{i}\int_{t_0}^t d\tau\,\Omega_\mathrm{L}(\tau)[\zeta'(\tau)-\zeta(\tau)]\Big\}.
    \label{Eq:Effective_Propagator_Intermediate}
\end{equation}
In Eq.~\eqref{Eq:Effective_Propagator_Intermediate}, \(\mathcal{A}(t)\) is the preexponential factor that is related to the integration over all possible excitonic states for both forward and backward paths. Furthermore, coefficients \((\zeta(t),\zeta'(t_0))\) are related to the boundary conditions satisfying \eqref{Eq:Equation_of_Motion_Exciton_Forward} and \eqref{Eq:Equation_of_Motion_Exciton_Backward}, respectively. 

To simplify \eqref{Eq:Effective_Propagator_Intermediate} we now express the solution of integrodifferential equations \eqref{Eq:Equation_of_Motion_Exciton_Forward} and \eqref{Eq:Equation_of_Motion_Exciton_Backward} in terms of the homogeneous propagator \(u(\tau,t_0)\equiv u(\tau-t_0)\), time-reversed propagator \(\tilde{u}(\tau,t)\), non-equilibrium Green function \(v(\tau,t)\), and drive-induced propagator \(h(\tau)=-\mathrm{i}\int_0^\tau d\tau'\,\Omega_\mathrm{L}(\tau')u(\tau-\tau')\), which we define according to the following sets of equations
\begin{align}
    \zeta'-\zeta=& \tilde{u}(\tau,t)\left[\zeta'_\mathrm{f}-\zeta(t)\right],
    \label{Eq:Boundary_Forward_Exciton}\\
    \zeta =& u(\tau,t_0)\,\zeta_\mathrm{i}+v(\tau,t)\left[\zeta'_\mathrm{f}-\zeta(t)\right]+h(\tau).
    \label{Eq:Boundary_Backward_Exciton}
\end{align}
We then substitute Eqs.~\eqref{Eq:Boundary_Forward_Exciton} and \eqref{Eq:Boundary_Backward_Exciton} into Eqs.~\eqref{Eq:Equation_of_Motion_Exciton_Forward} and \eqref{Eq:Equation_of_Motion_Exciton_Backward} to achieve
\begin{align}
    \left(\partial_\tau +\mathrm{i}\Delta_\mathrm{L}\right) u(\tau)&=-\int_0^\tau d\tau'\, f(\tau-\tau')u(\tau'),
    \label{eq:u_dyson}\\
    \left(\partial_\tau + \mathrm{i}\Delta_\mathrm{L} \right)v(\tau,t)&=-\int_0^\tau d\tau'\, f(\tau-\tau')v(\tau',t)+\int_0^t d\tau'\, \tilde f(\tau-\tau')\tilde u(\tau',t),
\label{eq:v_dyson}\\
    \left(\partial_\tau+\mathrm{i}\Delta_\mathrm{L}\right) h(\tau)&=-\int_0^\tau d\tau'\, f(\tau-\tau')h(\tau')-\mathrm{i}\Omega_\mathrm{L}(\tau),
\label{eq:h_dyson}
\end{align}
with \(u(0)=1\), \(v(0,t)=0\) and \(h(0)=0\), which are Eqs.~(\textcolor{blue}{1})-(\textcolor{blue}{3}) of the main text. We note that the equation of motion for the time-reversed homogeneous propagator can be achieved by employing \(\tilde{u}(\tau,t)=u^*(t-\tau)\).

To fix the boundary conditions for the time-dependent excitonic variables \((\zeta,\zeta')\), we set \(\tau=t_0\) in Eq.~\eqref{Eq:Boundary_Forward_Exciton} and \(\tau=t\) in Eq.~\eqref{Eq:Boundary_Backward_Exciton} to achieve
\begin{align}
    \zeta'(t_0)-\zeta(t_0)&=\tilde{u}(t_0,t)\left[\zeta'_\mathrm{f}-\zeta(t)\right], \label{Eq:Boundary_First}\\
    \zeta(t)&=u(t,t_0)\,\zeta_\mathrm{i}+v(t,t)\left[\zeta'_\mathrm{f}-\zeta(t)\right]+h(t).
\label{Eq:Boundary_Second}
\end{align}
We obtain the associated boundary conditions for \((\zeta,\bar{\zeta})\) by employ mapping \(\zeta\leftrightarrow\zeta'\) and perform complex conjugation. Using Eqs.~\eqref{eq:u_dyson}-\eqref{Eq:Boundary_Second}, we simplify the effective propagation Eq.~\eqref{Eq:Effective_Propagator_Intermediate}, and obtain \(\mathcal{J}(\cdot)\) as
\begin{equation}
    \mathcal{J}\left(\bar{\zeta}_\mathrm{f},\zeta'_\mathrm{f};t\mid\zeta_\mathrm{i},\bar{\zeta}'_\mathrm{i};0\right)=\mathcal{A}(t)\exp\Big\{\bar{\zeta}_\mathrm{f}\zeta(t)+\bar{\zeta}'_\mathrm{i}\zeta'(t_0)+h^*(t)[\zeta'_\mathrm{f}-\zeta(t)]\Big\}.
    \label{Eq:Effective_Propagator_Advanced}
\end{equation}

To calculate the preexponential factor, we impose trace preservation, ${\rm Tr}\,\rho_\mathrm{S}(t)=1$. In particular, we find \(\zeta(t)\) from \eqref{Eq:Boundary_Second} in terms of \(\zeta'_\mathrm{f}\), define \(w(t)=[1+v(t,t)]^{-1}\), and rewrite the entire exponent of Eq.~\eqref{Eq:Effective_Propagator_Advanced} as
\begin{equation}
    \theta_\mathcal{J}=\bar{\zeta}_\mathrm{f}\zeta'_\mathrm{f}+\zeta_\mathrm{i}\bar{\zeta}'_\mathrm{i}-w(t)[\bar{\zeta}_\mathrm{f}-h^*(t)-\tilde{u}(t_0,t)\bar{\zeta}'_\mathrm{i}][\zeta'_\mathrm{f}-h(t)-u(t,t_0)\zeta_\mathrm{i}].
    \label{Eq:Exponenet_Propagator}
\end{equation}
We then replace \eqref{Eq:Exponenet_Propagator} into \eqref{Eq:Effective_Propagator_Advanced}, set $\zeta'_\mathrm{f}=\zeta_\mathrm{f}$, and make use of the integral identity~\cite{weiss2012quantum}
\begin{equation*}
    \int\frac{d^2z}{\pi}\exp\{-\bar{z}z+\bar{z}a+zb\}=\exp\{ab\}
\end{equation*}
to perform the integration over $\zeta_\mathrm{f}$ with the measure $d\phi(\zeta_\mathrm{f})$ and obtain
\begin{equation}
    \int d\phi(\zeta_\mathrm{f})\,\mathcal{J}\left(\bar{\zeta}_\mathrm{f},\zeta_\mathrm{f};t\mid\zeta_\mathrm{i},\bar{\zeta}'_\mathrm{i};0\right)=\frac{\mathcal{A}(t)}{w(t)}\exp\{\zeta_\mathrm{i}\bar{\zeta}'_\mathrm{i}\}.
\end{equation}
Since $\exp\{\zeta_\mathrm{i}\bar{\zeta}'_\mathrm{i}\}$ is the trace kernel of the identity, trace preservation requires \(\mathcal{A}(t)=w(t)\).  

Using Eqs.~\eqref{Eq:Boundary_First} and \eqref{Eq:Boundary_Second}, we find \((\zeta(t),\zeta'(t_0))\) in terms of auxiliary propagators as
\begin{align}
    \zeta(t)&=w(t)[u(t,t_0)\zeta_\mathrm{i}+v(t,t)\zeta'_\mathrm{f}+h(t)],\label{Eq:zeta_t}\\
    \zeta'(t_0)&=\tilde{u}(t_0,t)w(t)(\zeta'_\mathrm{f}-h(t))+[1-\tilde{u}(t_0,t)w(t)u(t,t_0)]\zeta_\mathrm{i}.\label{Eq:zeta_prime_tzero}
\end{align}
Finally we substitute Eqs.~\eqref{Eq:zeta_t} and \eqref{Eq:zeta_prime_tzero} into \eqref{Eq:Effective_Propagator_Advanced} to obtain the final form of the effective propagator as
\begin{align}
    \mathcal{J}\left(\bar{\zeta}_\mathrm{f},\zeta'_\mathrm{f};t\mid\zeta_\mathrm{i},\bar{\zeta}'_\mathrm{i};0\right)=&w(t)\exp\bigg\{[\bar{\zeta}_\mathrm{f}-h^*(t)]w(t)u(t,t_0)\zeta_\mathrm{i}+\bar{\zeta}'_\mathrm{i}\tilde{u}(t_0,t)w(t)[\zeta'_\mathrm{f}-h(t)]\nonumber\\&+\bar{\zeta}_\mathrm{f}[1-w(t)]\zeta'_\mathrm{f}+\bar{\zeta}'_\mathrm{i}[1-\tilde{u}(t_0,t)w(t)u(t,t_0)]\zeta_\mathrm{i}+w(t)[h(t)\bar{\zeta}_\mathrm{f}+h^*(t)\zeta'_\mathrm{f}]-h(t)w(t)h^*(t)\bigg\}.
    \label{Eq:Effective_Propagator_Final}
\end{align}
Equation \eqref{Eq:Effective_Propagator_Final} is the most important result of this section. In the limiting case of zero temperature, \(T=0\), where \(\tilde{f}(\cdot)=0\) and thus \(v(t,t)=0\), and in the absence of driving, \(\Omega_\mathrm{L}(\tau)=0\), so that \(h(t)=0\), we obtain the same result as in Ref.~\cite{zhang2019exact}. We use this equation to obtain the exact non-Markovian master equation of an exciton interacting with a structured thermal bath.

\subsection{\label{Sec:Exact_Master_Equation}Derivation of the exact non-Markovian master equation}
In this section, we present the quantitative steps towards the derivation of the exact non-Markovian master equation, namely, Eq.~(\textcolor{blue}{6}) of the main text. To this aim, we first define \(\mathcal{C}_1=w(t)u(t,t_0)\), \(\mathcal{C}_2= 1-w(t)\) and \(\mathcal{C}_3= 1-\tilde{u}(t_0,t)w(t)u(t,t_0)\) and then take the derivative with respect to time of \eqref{Eq:Effective_Propagator_Final}, which, can be written as \(\partial_t\mathcal{J}(\cdot)=(\partial_tw(t)/w(t)+\partial_t\theta_\mathcal{J})\mathcal{J}(\cdot)\). This expression, generally speaking, depends on the initial values \((\zeta_\mathrm{i},\bar\zeta'_\mathrm{i})\). Since a master equation must be independent of the initial state, we eliminate these values using the identities 
\begin{align}
    \mathcal{C}_1\zeta_\mathrm{i}\mathcal{J}\left(\bar{\zeta}_\mathrm{f},\zeta'_\mathrm{f};t\mid\zeta_\mathrm{i},\bar{\zeta}'_\mathrm{i};0\right)&=\left[\partial_{\bar\zeta_\mathrm{f}}-\mathcal{C}_2\zeta'_\mathrm{f}-w(t)h(t)\right]\mathcal{J}\left(\bar{\zeta}_\mathrm{f},\zeta'_\mathrm{f};t\mid\zeta_\mathrm{i},\bar{\zeta}'_\mathrm{i};0\right),\\
    \mathcal{C}_1^*\bar\zeta'_\mathrm{i}\mathcal{J}\left(\bar{\zeta}_\mathrm{f},\zeta'_\mathrm{f};t\mid\zeta_\mathrm{i},\bar{\zeta}'_\mathrm{i};0\right)&=\left[\partial_{\zeta'_\mathrm{f}}-\mathcal{C}_2\bar\zeta_\mathrm{f}-w(t)h^*(t)\right]\mathcal{J}\left(\bar{\zeta}_\mathrm{f},\zeta'_\mathrm{f};t\mid\zeta_\mathrm{i},\bar{\zeta}'_\mathrm{i};0\right),
\end{align}
Introducing \(\mathcal{D}_f:=\partial_{\bar\zeta_\mathrm{f}}-\mathcal{C}_2\zeta'_\mathrm{f}-w(t)h(t)\), \(\mathcal{D}'_f:=\partial_{\zeta'_\mathrm{f}}-\mathcal{C}_2\bar\zeta_\mathrm{f}-w(t)h^*(t)\), and  \(\mathcal{J}:=\mathcal{J}\left(\bar{\zeta}_\mathrm{f},\zeta'_\mathrm{f};t\mid\zeta_\mathrm{i},\bar{\zeta}'_\mathrm{i};0\right)\) as shorthands for following equation, we achieve the time derivative as
\begin{align}
    \partial_t\mathcal{J}&=\Bigg[\frac{\partial_tw(t)}{w(t)}-\partial_t{h}^*(t)\mathcal{D}_f+\frac{\partial_t\mathcal{C}_1}{\mathcal{C}_1}\left(\bar\zeta_\mathrm{f}-h^*(t)\right)\mathcal{D}_f-\partial_th(t)\mathcal{D}'_f+\frac{\partial_t\mathcal{C}^*_1}{\mathcal{C}^*_1}\left(\zeta'_\mathrm{f}-h(t)\right)\mathcal{D}'_f\nonumber
    \\&+\bar\zeta_\mathrm{f}\partial_t\mathcal{C}_2\zeta'_\mathrm{f}+\frac{\partial_t\mathcal{C}_3}{\mathcal{C}_1\mathcal{C}^*_1}\mathcal{D}'_f\mathcal{D}_f+\bar{\zeta}_\mathrm{f}\partial_t(w(t)h(t))+\zeta'_\mathrm{f}\partial_t(w(t)h^*(t))-\partial_t\left(w(t)\left|h(t)\right|^2\right)\Bigg]\mathcal{J}.
    \label{Eq:Time_derivative_First}
\end{align}

To simplify \eqref{Eq:Time_derivative_First}, we define \(R(t)=\partial_tu(t,t_0)/u(t,t_0)\), and obtain 
\begin{equation}
    \frac{\partial_t\mathcal{C}_1}{\mathcal{C}_1}=\frac{\partial_tw(t)}{w(t)}+R(t),
\end{equation}
and \(\partial_t\mathcal{C}_2=-\partial_tw(t)\). Furthermore, direct calculation of the \(\partial_t\mathcal{C}_3\) yields
\begin{equation*}
    \frac{\partial_t\mathcal{C}_3}{\mathcal{C}_1\mathcal{C}_1^*}=-\frac{\partial_t\tilde{u}(t_0,t)w(t)u(t,t_0)+\tilde{u}(t_0,t)\partial_tw(t)u(t,t_0)+\tilde{u}(t_0,t)w(t)\partial_tu(t,t_0)}{(w(t)u(t,t_0))(w(t)\tilde{u}(t_0,t))},
\end{equation*}
which, upon the use of \(\partial_tw(t)=-\partial_tv(t,t)w^2(t)\) and \(\partial_tu(t,t_0)=R(t)u(t,t_0)\), reduces to
\begin{equation}
    \frac{\partial_t\mathcal{C}_3}{\mathcal{C}_1\mathcal{C}_1^*}=\partial_tv(t,t)-\left(R(t)+R^*(t)\right)(1+v(t,t)).
\end{equation}
Finally, we present \(\mathcal{D}'_f\mathcal{D}_f\) in terms of the \((\bar\zeta_\mathrm{f},\zeta'_\mathrm{f})\) and derivatives with respect to these variables. We then obtain the master equation from Eq.~\eqref{Eq:Time_derivative_First} by defining the thermal \((\tilde{\gamma}(t))\) and zero-temperature \((\gamma(t))\) decay rates as
\begin{equation}
    \tilde{\gamma}(t):=\partial_tv(t,t)-(R(t)+R^*(t))v(t,t),\quad\gamma(t):= -\frac{R(t)+R^*(t)}{2}.
    \label{Eq:Decay_rates}
\end{equation}
We use Eq.~\eqref{Eq:Decay_rates} to rewrite the undriven part~(namely, with \(h(t)=0\)) of the Eq.~\eqref{Eq:Time_derivative_First} as
\begin{equation}
    \partial_t\mathcal{J}_{h(t)=0}=\left[-\tilde{\gamma}(t)+(2\gamma(t)+\tilde{\gamma}(t))\partial_{\zeta'_\mathrm{f}}\partial_{\bar\zeta_\mathrm{f}}+(R(t)-\tilde{\gamma}(t))\bar{\zeta}_\mathrm{f}\partial_{\bar\zeta_\mathrm{f}}+(R^*(t)-\tilde{\gamma}(t))\zeta'_\mathrm{f}\partial_{\zeta'_\mathrm{f}}+\tilde{\gamma}(t)\bar\zeta_\mathrm{f}\zeta'_\mathrm{f}\right]\mathcal{J}_{h(t)=0}.
    \label{Eq:Pre_Master_unDriven}
\end{equation}

To calculate the driven part, we define
\begin{equation}
    r(t)=\mathrm{i}\left(\partial_th(t)-R(t)h(t)\right),
\end{equation}
and rearrange the \(h(t)\)-dependent terms of \eqref{Eq:Time_derivative_First} to achieve
\begin{equation}
    \partial_t\mathcal{J}_{h(t)}=-\mathrm{i}\left[r(t)\left(\bar{\zeta}_\mathrm{f}-\partial_{\zeta'_\mathrm{f}}\right)+r^*(t)\left(\partial_{\bar{\zeta}_\mathrm{f}}-\zeta'_\mathrm{f}\right)\right]\mathcal{J}_{h(t)}.
    \label{Eq:Pre_Master_Driven}
\end{equation}
We obtain the time derivative of the effective propagator by defining \(s(t)=\mathrm{i}(R(t)-R^*(t))/2\) and making use of Eqs.~\eqref{Eq:Pre_Master_unDriven} and \eqref{Eq:Pre_Master_Driven} as
\begin{align}
    \partial_t\mathcal{J}&=\Bigg[-\tilde{\gamma}(t)-\mathrm{i}s(t)\left(\bar{\zeta}_\mathrm{f}\partial_{\bar\zeta_\mathrm{f}}-\zeta'_\mathrm{f}\partial_{\zeta'_\mathrm{f}}\right)+\left(2\gamma(t)+\tilde{\gamma}(t)\right)\partial_{\zeta'_\mathrm{f}}\partial_{\bar\zeta_\mathrm{f}}\nonumber\\ &-\left(\gamma(t)+\tilde{\gamma}(t)\right)\left(\bar{\zeta}_\mathrm{f}\partial_{\bar\zeta_\mathrm{f}}+\zeta'_\mathrm{f}\partial_{\zeta'_\mathrm{f}}\right)-\mathrm{i}r(t)\left(\bar{\zeta}_\mathrm{f}-\partial_{\zeta'_\mathrm{f}}\right)-\mathrm{i}r^*(t)\left(\partial_{\bar{\zeta}_\mathrm{f}}-\zeta'_\mathrm{f}\right)+\tilde{\gamma}(t)\bar\zeta_\mathrm{f}\zeta'_\mathrm{f}\Bigg]\mathcal{J}.
    \label{Eq:Time_derivative_propagator_Final}
\end{align}
Since the operator acting on \(\mathcal{J}\) in Eq.~\eqref{Eq:Time_derivative_propagator_Final} depends only on the final variables \((\bar\zeta_\mathrm{f},\zeta'_\mathrm{f})\) and not on the initial ones, taking the time derivative of Eq.~\eqref{rho_system_first} gives the same equation for the reduced density matrix \(\rho_\mathrm{S}(\bar\zeta_\mathrm{f},\zeta'_\mathrm{f};t)=\bra{\zeta_\mathrm{f}}\rho_\mathrm{S}(t)\ket{\zeta'_\mathrm{f}}\). To convert it into operator form, we use the action of the excitonic operators on the unnormalized coherent states, \(b\ket{\zeta'}=\zeta'\ket{\zeta'}\), \(\bra{\zeta}b^\dagger=\bar\zeta\bra{\zeta}\), \(b^\dagger\ket{\zeta'}=\partial_{\zeta'}\ket{\zeta'}\) and \(\bra{\zeta}b=\partial_{\bar\zeta}\bra{\zeta}\), which yield the mappings
\begin{align}
    \bra{\zeta_\mathrm{f}}b^\dagger\rho_\mathrm{S}\ket{\zeta'_\mathrm{f}}&=\bar\zeta_\mathrm{f}\,\rho_\mathrm{S}, &
    \bra{\zeta_\mathrm{f}}b\,\rho_\mathrm{S}\ket{\zeta'_\mathrm{f}}&=\partial_{\bar\zeta_\mathrm{f}}\rho_\mathrm{S},\nonumber\\
    \bra{\zeta_\mathrm{f}}\rho_\mathrm{S}\,b\ket{\zeta'_\mathrm{f}}&=\zeta'_\mathrm{f}\,\rho_\mathrm{S}, &
    \bra{\zeta_\mathrm{f}}\rho_\mathrm{S}\,b^\dagger\ket{\zeta'_\mathrm{f}}&=\partial_{\zeta'_\mathrm{f}}\rho_\mathrm{S},
    \label{Eq:Mapping}
\end{align}
and, consequently,
\begin{align}
    b\,\rho_\mathrm{S}\,b^\dagger&\mapsto\partial_{\zeta'_\mathrm{f}}\partial_{\bar\zeta_\mathrm{f}}\rho_\mathrm{S}, &
    b^\dagger\rho_\mathrm{S}\,b&\mapsto\bar\zeta_\mathrm{f}\zeta'_\mathrm{f}\,\rho_\mathrm{S},\nonumber\\
    b^\dagger b\,\rho_\mathrm{S}&\mapsto\bar\zeta_\mathrm{f}\partial_{\bar\zeta_\mathrm{f}}\rho_\mathrm{S}, &
    \rho_\mathrm{S}\,b^\dagger b&\mapsto\zeta'_\mathrm{f}\partial_{\zeta'_\mathrm{f}}\rho_\mathrm{S},\nonumber\\
    \rho_\mathrm{S}\,b\,b^\dagger&\mapsto\left(1+\zeta'_\mathrm{f}\partial_{\zeta'_\mathrm{f}}\right)\rho_\mathrm{S}, &
    [b^\dagger,\rho_\mathrm{S}]&\mapsto\left(\bar\zeta_\mathrm{f}-\partial_{\zeta'_\mathrm{f}}\right)\rho_\mathrm{S},\nonumber\\
    [b,\rho_\mathrm{S}]&\mapsto\left(\partial_{\bar\zeta_\mathrm{f}}-\zeta'_\mathrm{f}\right)\rho_\mathrm{S}. & &
    \label{Eq:Mapping_Composite}
\end{align}
Applying these mappings term by term to Eq.~\eqref{Eq:Time_derivative_propagator_Final}, we obtain the exact non-Markovian master equation
\begin{align}
    \partial_t\rho_\mathrm{S}(t)=&-\mathrm{i}\left[s(t)\,b^\dagger b+r(t)\,b^\dagger+r^*(t)\,b,\;\rho_\mathrm{S}(t)\right]+\gamma(t)\left[2b\,\rho_\mathrm{S}(t)\,b^\dagger-b^\dagger b\,\rho_\mathrm{S}(t)-\rho_\mathrm{S}(t)\,b^\dagger b\right]\nonumber\\  &+\tilde\gamma(t)\left[b\,\rho_\mathrm{S}(t)\,b^\dagger+b^\dagger\rho_\mathrm{S}(t)\,b-b^\dagger b\,\rho_\mathrm{S}(t)-\rho_\mathrm{S}(t)\,b\,b^\dagger\right].
    \label{Eq:Master_Equation_initial}
\end{align}
By defining the effective exciton Hamiltonian as \(H_\mathrm{eff}(t)=\hbar\big[s(t)b^\dagger b+r(t)b^\dagger+r^*(t)b\big]\), the emission and absorption rates as \(\Gamma_-(t)=2\gamma(t)+\tilde{\gamma}(t)\) and \(\Gamma_+(t)=\tilde{\gamma}(t)\), and the dissipator as \(\mathcal D[b_\nu]\rho_\mathrm{S}(t)=b_\nu\rho_\mathrm{S}(t)b_\nu^\dagger-(1/2)\{b_\nu^\dagger b_\nu,\rho_\mathrm{S}(t)\}\) for \(\nu\in\{+,-\}\), with \(b_-\equiv b\) and \(b_+\equiv b^\dagger\), we obtain the exact non-Markovian master equation of the finite-temperature driven-dissipative exciton as
\begin{align}
    \partial_t\rho_\mathrm{S}(t)&=-\frac{\mathrm{i}}{\hbar}[H_\mathrm{eff}(t),\rho_\mathrm{S}(t)]+\sum_{\nu}\Gamma_\nu(t)\mathcal D[b_\nu]\rho_\mathrm{S}(t),
    \label{Eq:Master_Equation_final}
\end{align}
which is Eq.~(\textcolor{blue}{6}) of the manuscript.

\section{\label{Sec:Spectral_Decompose} Spectral decomposition of the dynamical generator}

To obtain the eigenvalues and eigen-operators of the generator associated with the master equation \eqref{Eq:Master_Equation_final}~(namely, the linear operator \(\mathcal{L}(t)\) in the rewritten form \(\partial_t\rho_\mathrm{S}(t)=\mathcal{L}(t)\rho_\mathrm{S}(t)\)), we introduce the normally ordered characteristic function
\begin{equation}
    \chi(\xi,t)=\mathrm{Tr}\big[\rho_\mathrm{S}(t)\,e^{\xi b^\dagger}e^{-\bar\xi b}\big],
    \label{Eq:chi_def}
\end{equation}
which determines \(\rho_\mathrm{S}(t)\) uniquely and satisfies \(\chi(0,t)=\mathrm{Tr}\,\rho_\mathrm{S}(t)=1\). 
Differentiating the two exponentials of the operator \(e^{\xi b^\dagger}e^{-\bar\xi b}\) in Eq.~\eqref{Eq:chi_def} gives
\begin{equation*}
    b^\dagger e^{\xi b^\dagger}e^{-\bar\xi b}=\partial_\xi\big(e^{\xi b^\dagger}e^{-\bar\xi b}\big),\qquad
    e^{\xi b^\dagger}e^{-\bar\xi b}\,b=-\partial_{\bar\xi}\big(e^{\xi b^\dagger}e^{-\bar\xi b}\big),
\end{equation*}
while the bosonic commutation relation \eqref{Eq:Bosonic_Commutation}, through \(e^{-\bar\xi b}b^\dagger e^{\bar\xi b}=b^\dagger-\bar\xi\) and \(e^{-\xi b^\dagger}b\,e^{\xi b^\dagger}=b+\xi\), yields
\begin{equation}
    e^{\xi b^\dagger}e^{-\bar\xi b}\,b^\dagger=\big(\partial_\xi-\bar\xi\big)\big(e^{\xi b^\dagger}e^{-\bar\xi b}\big),\qquad
    b\,e^{\xi b^\dagger}e^{-\bar\xi b}=\big(\xi-\partial_{\bar\xi}\big)\big(e^{\xi b^\dagger}e^{-\bar\xi b}\big).
    \label{Eq:X_identities}
\end{equation}

Since \(\mathrm{Tr}\big[A\rho_\mathrm{S}B\,e^{\xi b^\dagger}e^{-\bar\xi b}\big]=\mathrm{Tr}\big[\rho_\mathrm{S}\,B\,e^{\xi b^\dagger}e^{-\bar\xi b}A\big]\) for any operators \(A\) and \(B\), an operator acting on \(\rho_\mathrm{S}\) from the left (right) acts on \(e^{\xi b^\dagger}e^{-\bar\xi b}\) from the right (left). Applying Eq.~\eqref{Eq:X_identities} accordingly, and denoting by \(\mapsto\) the correspondence between an operator and its characteristic function, we obtain for the terms included in the Lindblad generator
\begin{align}
    b\rho_\mathrm{S}b^\dagger&\mapsto-\partial_\xi\partial_{\bar\xi}\chi, &
    b^\dagger\rho_\mathrm{S}b&\mapsto\big(1+\xi\partial_\xi+\bar\xi\partial_{\bar\xi}-\partial_\xi\partial_{\bar\xi}-|\xi|^2\big)\chi,\nonumber\\
    b^\dagger b\rho_\mathrm{S}&\mapsto\big(\bar\xi\partial_{\bar\xi}-\partial_\xi\partial_{\bar\xi}\big)\chi, &
    \rho_\mathrm{S}b^\dagger b&\mapsto\big(\xi\partial_\xi-\partial_\xi\partial_{\bar\xi}\big)\chi,\nonumber\\
    bb^\dagger\rho_\mathrm{S}&\mapsto\big(1+\bar\xi\partial_{\bar\xi}-\partial_\xi\partial_{\bar\xi}\big)\chi, &
    \rho_\mathrm{S}bb^\dagger&\mapsto\big(1+\xi\partial_\xi-\partial_\xi\partial_{\bar\xi}\big)\chi,\nonumber\\
    [b^\dagger,\rho_\mathrm{S}]&\mapsto-\bar\xi\chi, &
    [b,\rho_\mathrm{S}]&\mapsto-\xi\chi.
    \label{Eq:chi_correspondences}
\end{align}
Consequently, the Lindblad dissipator terms in the master equation become
\begin{align}
    \mathcal{D}[b]\rho_\mathrm{S}(t)&\mapsto-\tfrac{1}{2}(\xi\partial_\xi+\bar\xi\partial_{\bar\xi})\chi(\xi, t),\\
    \mathcal{D}[b^\dagger]\rho_\mathrm{S}(t)&\mapsto[\tfrac{1}{2}(\xi\partial_\xi+\bar\xi\partial_{\bar\xi})-|\xi|^2]\chi(\xi, t).
\end{align}
Substituting these results into Eq.~\eqref{Eq:Master_Equation_final} and using \(\Gamma_-(t)-\Gamma_+(t)=2\gamma(t)\), \(\Gamma_+(t)=\tilde\gamma(t)\) and \(R(t)=-\gamma(t)-\mathrm{i}s(t)\), which follows from Eq.~\eqref{Eq:Decay_rates} and the definition of \(s(t)\) in \S~\ref{Sec:Exact_Master_Equation}, we obtain the first-order equation \(\partial_t\chi(\xi,t)=\mathcal{L}_\chi(t)\chi(\xi,t)\) with
\begin{equation}
    \mathcal{L}_\chi(t)=R^*(t)\,\xi\partial_\xi+R(t)\,\bar\xi\partial_{\bar\xi}-\tilde\gamma(t)|\xi|^2+\mathrm{i}\big[r^*(t)\xi+r(t)\bar\xi\big].
    \label{Eq:chi_generator}
\end{equation}
We now use \eqref{Eq:chi_generator} to calculate the eigenvalues and the right and left eigenfunctions of the excitonic system.

\emph{Right eigenfunctions}-- We note that the operators \(\xi\partial_\xi\) and \(\bar\xi\partial_{\bar\xi}\) in Eq.~\eqref{Eq:chi_generator} count the powers of \(\xi\) and \(\bar\xi\), the term \(-\tilde\gamma(t)|\xi|^2\) is compensated by a Gaussian (the characteristic function of a thermal state), and the linear term is compensated by a displacement factor. Therefore, we shall consider the ansatz
\begin{equation}
    \mathcal{B}_{mn}(\xi,t)=\bar\xi^{\,m}\xi^{\,n}\exp\{-N(t)|\xi|^2+\alpha^*(t)\xi-\alpha(t)\bar\xi\},
    \label{Eq:chi_ansatz}
\end{equation}
for which \(\xi\partial_\xi \mathcal{B}_{mn}(\xi,t)=(n-N(t)|\xi|^2+\alpha^*(t)\xi)\mathcal{B}_{mn}(\xi,t)\) and \(\bar\xi\partial_{\bar\xi}\mathcal{B}_{mn}(\xi,t)=(m-N(t)|\xi|^2-\alpha(t)\bar\xi)\mathcal{B}_{mn}(\xi,t)\). 
Here $m,n\in\{0,1,2,\dots\}$ are non-negative integers labelling the eigenfunction,
namely the powers of $\bar{\xi}$ and $\xi$, respectively.
Inserting these into Eq.~\eqref{Eq:chi_generator}, we obtain
\begin{equation}
    \frac{\mathcal{L}_\chi(t) \mathcal{B}_{mn}(\xi,t)}{\mathcal{B}_{mn}(\xi,t)}=mR(t)+nR^*(t)+\big(2\gamma(t) N(t)-\tilde\gamma(t)\big)|\xi|^2+\left(R^*(t)\alpha^*(t)+\mathrm{i}r^*(t)\right)\xi-\left(R(t)\alpha(t)-\mathrm{i}r(t)\right)\bar\xi.
\end{equation}
The right-hand side is independent of \(\xi\), and hence \(\mathcal{B}_{mn}(\xi,t)\) is a right eigenfunction of Eq.~\eqref{Eq:chi_generator}, if and only if the coefficients of \(|\xi|^2\), \(\xi\) and \(\bar\xi\) vanish, namely, we set
\begin{equation}
    N(t)=\frac{\tilde\gamma(t)}{2\gamma(t)},\qquad \alpha(t)=\frac{\mathrm{i}\,r(t)}{R(t)},
    \label{Eq:chi_conditions}
\end{equation}
for which the eigenvalue reads \(\lambda_{mn}(t)=mR(t)+nR^*(t)\). Using \(R(t)=-\gamma(t)-\mathrm{i}s(t)\), this becomes
\begin{equation}
    \lambda_{mn}(t)=-(m+n)\gamma(t)-\mathrm{i}(m-n)s(t),\qquad m,n=0,1,2,\dots
    \label{Eq:lambda_mn}
\end{equation}
The integers $m$ and $n$ have a direct physical meaning. Comparing Eq.~\eqref{Eq:chi_ansatz} with the
Taylor expansion of the characteristic function, $\chi(\xi,t)=\sum_{mn}(-\bar{\xi})^m\xi^n
\langle b^{\dagger n}b^m\rangle/(m!\,n!)$, shows that the mode $(m,n)$ is associated with the
normally ordered moment $\langle b^{\dagger n}b^m\rangle$, i.e., $m$ ($n$) counts the
annihilation (creation) operators of the exciton. Accordingly, the sum $m+n$ sets the
order of the moment and hence the relaxation rate $(m+n)\gamma(t)$, while the difference
$m-n$ is the coherence order: modes with $m=n$ describe populations and do not oscillate,
whereas modes with $m\neq n$ describe coherences between Fock states whose excitation
numbers differ by $|m-n|$ and rotate at the frequency $(m-n)s(t)$. The mode $m=n=0$
($\lambda_{00}=0$) is the instantaneous fixed point discussed below.

Since \(e^{-N(t)|\xi|^2}\) is the characteristic function of a thermal state with occupation \(N(t)\), and \(e^{\alpha^*(t)\xi-\alpha(t)\bar\xi}\) corresponds to a displacement by \(\alpha(t)\), the zero mode \(\mathcal{B}_{00}(\xi,t)\) [\(\lambda_{00}(t)=0\)] is, for \(\gamma(t)>0\), a displaced thermal state with occupation \(N(t)=\tilde\gamma(t)/[2\gamma(t)]=\Gamma_+(t)/[\Gamma_-(t)-\Gamma_+(t)]\) and amplitude \(\alpha(t)=\mathrm{i}r(t)/R(t)\), i.e.\ the instantaneous fixed point of \(\partial_t\langle b\rangle=R(t)\langle b\rangle-\mathrm{i}r(t)\), which follows from Eq.~\eqref{Eq:chi_generator} by comparing the coefficients of \(\bar\xi\). For \(\gamma(t)<0\), all modes with \(m+n>0\) grow; \(\mathcal{B}_{00}(\xi,t)\) then remains a physical but unstable fixed point if \(N(t)\geq0\) (i.e., \(\tilde{\gamma}(t)\leq0\)), and no physical fixed point exists if \(N(t)<0\). The drive enters only through \(\alpha(t)\) and leaves the eigenvalues unchanged, while \(\tilde\gamma(t)\) enters only through \(N(t)\).

\emph{Left eigenfunctions}-- Since all right eigenfunctions \(\mathcal{B}_{mn}(\xi,t)\) share the factor \(e^{-N(t)|\xi|^2+\alpha^*(t)\xi-\alpha(t)\bar\xi}\), the expansion \(\chi(\xi,t)=\sum_{mn}c_{mn}(t)\,\mathcal{B}_{mn}(\xi,t)\) is equivalent to a power series obtained by multiplying \(\chi\) by the inverse of this factor, \(\chi(\xi,t)\,e^{N(t)|\xi|^2-\alpha^*(t)\xi+\alpha(t)\bar\xi}=\sum_{mn}c_{mn}(t)\,\bar\xi^{\,m}\xi^{\,n}\). The expansion coefficients
\begin{equation}
    c_{mn}(t)=\frac{1}{m!\,n!}\,\partial_{\bar\xi}^{\,m}\partial_\xi^{\,n}\Big[\chi(\xi,t)\,e^{N(t)|\xi|^2-\alpha^*(t)\xi+\alpha(t)\bar\xi}\Big]_{\xi=0}
    \label{Eq:left_coefficients}
\end{equation}
are the coordinates of \(\rho_\mathrm{S}(t)\) along the right eigenfunctions \(\mathcal{B}_{mn}(\xi,t)\), and define the left eigen-operators \(\mathcal{Q}_{mn}\) through \(c_{mn}(t)=\mathrm{Tr}[\mathcal{Q}^\dagger_{mn}\rho_\mathrm{S}(t)]\). For \(N(t)=\alpha(t)=0\)~(zero temperature and no drive), the Taylor expansion of Eq.~\eqref{Eq:chi_def}, 
\begin{equation*}
    \chi(\xi,t)=\sum_{mn}\frac{(-\bar\xi)^m\xi^n}{m!\,n!}\langle b^{\dagger n}b^m\rangle,
\end{equation*}
reduces Eq.~\eqref{Eq:left_coefficients} to \(c_{mn}(t)=(-1)^m\langle b^{\dagger n}b^m\rangle/(m!\,n!)\), so the left eigen-operators are \(\mathcal{Q}^\dagger_{mn}=(-1)^m b^{\dagger n}b^m/(m!\,n!)\), i.e., up to normalization, the normally ordered moments \(b^{\dagger n}b^m\).

For \(\Omega_L(t)=0\) and the diagonal initial state \(\rho_\mathrm{S}(0)=[1-\rho_{\mathrm{S},\jmath}(0)]|0\rangle\langle 0|+\rho_{\mathrm{S},\jmath}(0)|1\rangle\langle 1|\), we have \(\chi(\xi,0)=1-\rho_{\mathrm{S},\jmath}(0)|\xi|^2\), and the exact map gives
\begin{equation}
    \chi(\xi,t)=\big[1-\rho_{\mathrm{S},\jmath}(0)|u(t)|^2|\xi|^2\big]e^{-v(t,t)|\xi|^2}.
\label{Eq:chi_diag}
\end{equation}
Since \(e^{-v|\xi|^2}\) is the characteristic function of a thermal state with mean occupation \(v\), and \(-|\xi|^2e^{-v|\xi|^2}=\partial_v e^{-v|\xi|^2}\), the populations read
\begin{equation}
    \langle n|\rho_\mathrm{S}(t)|n\rangle=\Big[1+\rho_{\mathrm{S},\jmath}(0)|u(t)|^2\partial_v\Big]\frac{v^n}{(1+v)^{n+1}}\bigg|_{v=v(t,t)},
\label{Eq:Pn_diag}
\end{equation}
and all coherences vanish. The asymptote follows from \(|u(t)|^2\to Z^2\) and \(v(t,t)\to v(\infty,\infty)\). Hence,
\begin{equation}
D[\rho^{(\jmath)}_\mathrm{S}(t),\rho^{(\jmath)}_\mathrm{S}(\infty)]=\frac12\sum_n\left|\Big[1+\rho_{\mathrm{S},\jmath}(0)|u(t)|^2\partial_v\Big]\frac{v^n}{(1+v)^{n+1}}\bigg|_{v=v(t,t)}-\Big[1+\rho_{\mathrm{S},\jmath}(0)Z^2\partial_v\Big]\frac{v^n}{(1+v)^{n+1}}\bigg|_{v=v(\infty,\infty)}\right|.
\label{Eq:D_SM}
\end{equation}
At \(T=0\), \(v(t,t)=v(\infty,\infty)=0\), only \(n=0,1\) contribute, and Eq.~\eqref{Eq:D_SM} reduces exactly to \(D=\rho_{\mathrm{S},\jmath}(0)\,\big||u(t)|^2-Z^2\big|\), which is Eq.~(\textcolor{blue}{9}) of the main text. For \(T\neq0\), \(v^n/(1+v)^{n+1}\) does not depend on \(\rho_{\mathrm{S},\jmath}(0)\) and breaks proportionality.

\subsection{Condition for the Mpemba effect}
For \(\rho_{{\rm S},10}(0)=0\), the mean occupation is \(\langle b^\dagger b\rangle_\jmath(t)=\rho_{{\rm S},\jmath}(0)|u(t)|^2+v(t,t)\). Its deviation from the asymptotic value is
\begin{equation}
    \delta_\jmath(t)=\rho_{{\rm S},\jmath}(0)\mathcal{A}(t)+\mathcal{B}(t),
\end{equation}
where \(\mathcal{A}(t)=|u(t)|^2-Z^2\), and \(\mathcal{B}(t)=v(t,t)-v(\infty,\infty)\). For \(v\ll1\), the trace distance reduces to \(|\delta_\jmath(t)|\). For two initial populations \(p_>\) and \(p_<\) with \(p_>>p_<\), the condition
\(|\delta_>|<|\delta_<|\) gives, after squaring,
\begin{equation}
    (p_>-p_<)\,\mathcal{A}\left[(p_>+p_<)\mathcal{A}+2\mathcal{B}\right]<0 .
\end{equation}
Dividing by \((p_>-p_<)\mathcal{A}^2>0\) yields
\begin{equation}
    -\frac{\mathcal{B}(t)}{\mathcal{A}(t)}>\frac{p_>+p_<}{2}.
\end{equation}
The condition is exact for the distance measured by \(\langle b^\dagger b\rangle\). At \(T=0\), \(\mathcal{B}=0\) and it is never satisfied. In the Markovian limit, \(Z=0\) and \(v(t,t)=n(\omega_{\rm X})[1-|u(t)|^2]\), so that \(-\mathcal{B}/\mathcal{A}=n(\omega_{\rm X})\) is constant and no crossing occurs.

\end{widetext}

\bibliography{apssamp,SM}



\end{document}